\documentclass[11pt]{article}
\pdfoutput=1
\usepackage[utf8]{inputenc}
\usepackage[english]{babel}
\usepackage{scrextend}
\usepackage{jheppub} 
\usepackage{mathtools,amsthm}
\usepackage{tikz}
\usepackage{xcolor}
\usepackage{enumitem}
\usepackage{comment}
\usepackage{mathrsfs}
\usepackage{braket}
\deffootnote{1.5em}{0em}{\thefootnotemark\ \ }
\usepackage{lmodern,amsmath,amssymb,mathtools,microtype,enumitem}
\usepackage{xcolor,fancyhdr,titlesec,booktabs,tabularx}
\usepackage{tikz,pgfplots,caption}
\usetikzlibrary{arrows.meta,decorations.pathmorphing,calc}
\pgfplotsset{compat=1.18}
\usetikzlibrary{arrows.meta,decorations.markings,decorations.pathreplacing}
\definecolor{ink}{RGB}{30,48,67}
\definecolor{blue}{RGB}{35,99,159}
\definecolor{red}{RGB}{163,54,55}
\definecolor{green}{RGB}{37,119,96}
\definecolor{gold}{RGB}{204,128,37}
\definecolor{purple}{RGB}{119,73,151}
\usepackage{jheppub}

\usepackage{amssymb} 
\usepackage{amsmath}
\usepackage{mathtools}
\usepackage{amsfonts}    
\usepackage{dsfont}
\usepackage{pdfpages}
\usepackage{verbatim}
\usepackage{stmaryrd}
\usepackage{enumitem}
\usepackage[T1]{fontenc}
\usepackage{lmodern,amsmath,amssymb,mathtools,mathrsfs,microtype}
\usepackage{tensor}
\usepackage{mathrsfs}
\usepackage{textgreek} 
\usepackage{euscript}
\usepackage[smalltableaux]{ytableau}
\ytableausetup{centertableaux}
\usepackage{tikz}
\usetikzlibrary{decorations.markings}
\usepackage{slashed}
\usepackage{datetime}
\usepackage{braket}
\usepackage{bbold}

\usepackage{simpler-wick}
\usetikzlibrary{shapes}
\usetikzlibrary{arrows}
\usetikzlibrary{decorations.pathmorphing}
\usetikzlibrary{decorations.markings}
\usetikzlibrary{shapes.misc}
\tikzset{snake it/.style={decorate, decoration=snake}}
\tikzset{cross/.style={cross out, draw=black, minimum size=2*(#1-\pgflinewidth), inner sep=0pt, outer sep=0pt},
cross/.default={1pt}}
\usetikzlibrary{shapes.geometric}
\tikzset{
    partial ellipse/.style args={#1:#2:#3}{
        insert path={+ (#1:#3) arc (#1:#2:#3)}
    }
}

\usepackage{subcaption}

\newcommand{\ba}{\begin{align}}

\newcommand{\be}{\begin{equation}}
\newcommand{\ee}{\end{equation}}
\def\bd{\begin{tikzpicture}}
\def\ed{\end{tikzpicture}}
\DeclareMathOperator\tr{tr}

\allowdisplaybreaks

\def\tg{\textcolor{\darkgreen}}
\def\tdb{\textcolor{\darkblue}}

\def\tb{\textcolor{blue}}
\def\tred{\textcolor{red}}
\def\tpp{\textcolor{\darkpurple}}

\def\XXint#1#2#3{{\setbox0=\hbox{$#1{#2#3}{\int}$}
     \vcenter{\hbox{$#2#3$}}\kern-.5\wd0}}

\definecolor{light-gray}{gray}{0.75}
\def\pphi{\phi}

\renewcommand\d{\text{d}}

\newcommand{\e}{\mathrm{e}}

\newcommand{\R}{\mathcal{R}}

\def\zz{{\rm z}}
\def\zone{\zz_1}
\def\ztwo{\zz_2}
\def\zthree{\zz_3}
\def\zfour{\zz_4}

\usepackage{lmodern,amsmath,amssymb,mathtools,microtype}

\usetikzlibrary{arrows.meta,decorations.pathmorphing,calc}

\renewcommand{\leq}{\leqslant}

\usepackage{esint}

\newcommand{\ii }{\mathrm i}

\newcommand{\dd}{\mathrm d}

\def\sfq{{\mathsf{q}}}

\definecolor{bleudefrance}{rgb}{0.19, 0.55, 0.91}

\definecolor{vert}{rgb}{0.1367 0.543 0.1367}

\definecolor{pink}{rgb}{1.0, 0.13, 0.32}

\tikzset{
  edge/.style={draw=black!70,line width=0.65pt,line cap=round,line join=round},
  vertex/.style={draw=vertexgreen,line width=1.5pt,line cap=round,line join=round},
  plaquette/.style={draw=plaquettered,line width=1.5pt,line cap=round,line join=round}
}

\def\darkblue{blue!80!black}
\usepackage{lmodern,amsmath}
\usetikzlibrary{arrows.meta,decorations.markings,decorations.pathmorphing}
\def\blueVzero{{{\mathbf V}(t_1)}}
\def\blueVone{{{\mathbf V}(t_2)}}

\def\nspc{\hspace{-.5pt}}
\def\spc{\hspace{1pt}}
\def\smpc{\hspace{.5pt}}
\def\bea{\begin{eqnarray}}
\def\eea{\end{eqnarray}}
\def\is{& = & }
\def\diag{{\rm diag}}
\def\ii {{\mathrm i}}
\def\vV{{\mbox{\tiny $V$\!}}}
\def\vW{{\mbox{\tiny $W$\!}}}
\newcommand{\sixj}[6]{\biggl\{\!\mbox{$\begin{array}{ccc} #1 \! & #2 \! & #3 \\[0mm]  #4  & #5  & #6  \end{array}$}\!\biggr\}}

\def\dark-blue{blue!90!black}
\def\darkred{red!80!black}
\def\darkgreen{green!20!black}
\def\darkpurple{blue!90!black}
\tikzset{
  observer/.style={
    draw=black,
    line width=1pt,
    line cap=round
  },
  particle/.style={
    draw=particleblue,
    line width=0.95pt,
    line cap=round,
    line join=round
  },
  particletwo/.style={
    draw=red,
    line width=0.95pt,
    line cap=round,
    line join=round
  },
  panel label/.style={
    font=\small,
    anchor=north,
    inner sep=0pt
  },
  pole label/.style={
    font=\small,
    anchor=south,
    inner sep=0pt
  }
}
  \tikzset{particle/.append style={
    decorate,
    decoration={snake,amplitude=1.45pt,segment length=7pt,
                pre length=0pt,post length=0pt}
  }}
  \tikzset{particletwo/.append style={
    decorate,
    decoration={snake,amplitude=1.45pt,segment length=7pt,
                pre length=0pt,post length=0pt}
  }}

\numberwithin{equation}{section}
  
\begin{document}
\definecolor{SWblue}{HTML}{245C9B}
\definecolor{SWred}{HTML}{B53636}
\definecolor{SWaxis}{HTML}{8B9199}
\definecolor{particleblue}{RGB}{30,103,190}
\def\ii {{\mathrm i}}
\addtolength{\abovedisplayskip}{1mm}
\addtolength{\belowdisplayskip}{1mm}
\addtolength{\parskip}{1.2mm}
\title{\centering Towards a holographic dual description\\[1mm] of de Sitter shockwave scattering}

\author{ Tommaso Marini, Herman Verlinde }

\affiliation{Department of Physics, Princeton University, Princeton, NJ 08544, USA}
\affiliation{Leinweber Forum for Theoretical Physics, Princeton University, Princeton, NJ 08544, USA}

\abstract{We study the shockwave scattering amplitude in 3D de Sitter gravity and make a direct comparison with the out-of-time-ordered amplitude of HKLL-type operators in a pair of double-scaled SYK models. We show that the SYK amplitude exactly reproduces the gravity answer to all orders in the $G_N$ eikonal expansion. The holographic mapping identifies the impact angle of the de Sitter scattering process with the Euclidean time difference between the two sets of operators in the OTOC. The angular shockwave profile along the horizon and the opening angle of the 3D geometry follow on the SYK side from the KMS restriction that selects a $2\pi v<2\pi$ segment of the `fake' thermal circle.
The geometric basis for the holographic dictionary is the direct parallel between Streicher's twisted two-point function  and the shockwave jump in de Sitter spacetime. To make the correspondence work, the two SYK models must be treated as each other's complex conjugate. We comment on possible microscopic realizations of such a complex pair of SYK models.
}

\maketitle

\newpage 
\section{Introduction} 

\vspace{-1mm}

In this paper, we study observer-anchored  shockwave  amplitudes in 3D de Sitter gravity and establish a new precise link with correlators of the coupled DSSYK model introduced in \cite{Narovlansky:2023lfz}. 
Our main object of study will be the out-of-time-ordered correlator (OTOC). 
On the gravity side, the OTOC gives a sensitive probe of the characteristic de Sitter horizon dynamics and thus provides a sensitive test for holography   \cite{Kolchmeyer:2024fly,Narovlansky:2025dynamics, Chen:2026boh,Milekhin:2026tbi,Cui:2026bcd, Harlow:2026pwe}. In the microscopic theory, the OTOC is defined as the 
crossed four-point function
\bea
    \label{eq:VW-OTOC}
        {\mathcal F}_{\rm OTOC}(\mathbf{t}) & \equiv & {\rm Tr}{\bigl({\mathbf{V}(t_4)} {\mathbf{W}(t_3)}
       {\mathbf{V}(t_2)}{\mathbf{W}(t_1)}\bigr)} .
\eea 
 One often makes the special choice $t_1=t_3 =0$ and $t_2=t_4 = T$.  For real $T$ smaller than the scrambling time, the OTOC exhibits Lyapunov behavior. 
 \medskip

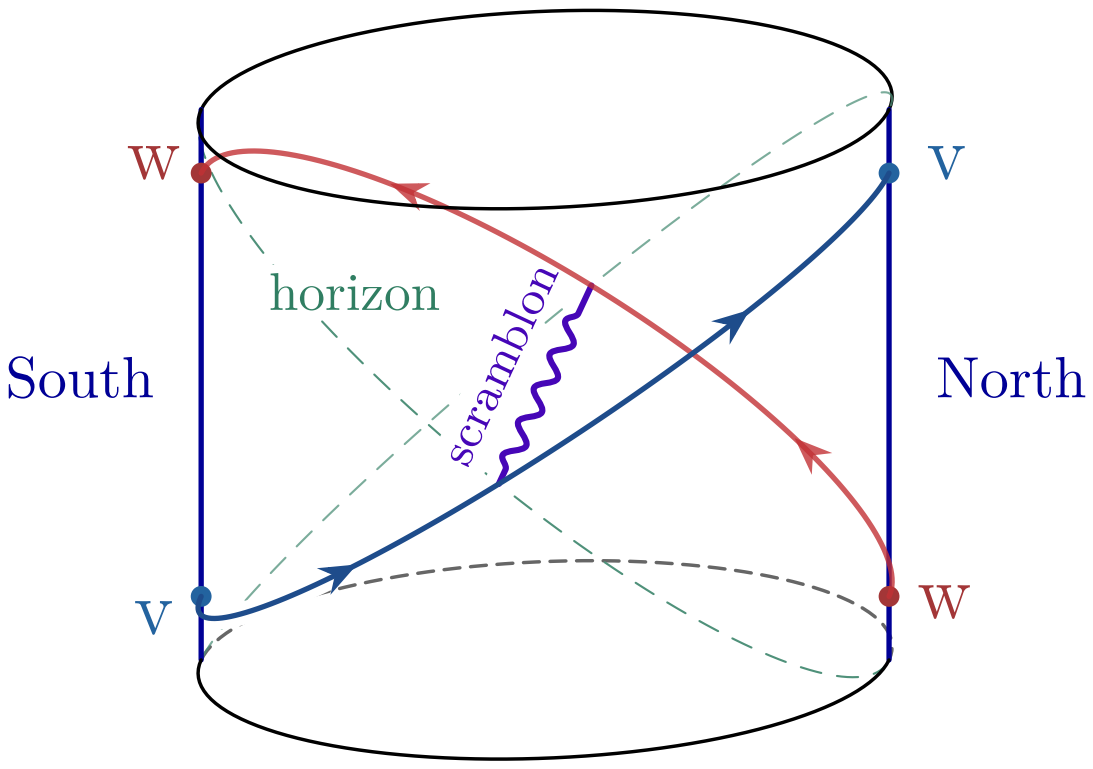
\begin{figure}[hbtp]
\centering
\begingroup
\definecolor{otocBlue}{RGB}{30,76,139}
\definecolor{otocRed}{RGB}{194,49,53}
\definecolor{otocObserver}{RGB}{0,0,150}
\definecolor{otocGreen}{RGB}{48,126,98}
\definecolor{otocScramblon}{RGB}{70,06,183}
\def\Radius{3.25}
\def\Depth{1.25}
\def\BoundaryTime{2.60}
\def\ParticleTime{2.00}

\begin{tikzpicture}[
  x={(1cm,0cm)},y={(0.35cm,0.75cm)},z={(0cm,1cm)},scale=.7,
  line cap=round,line join=round,font=\normalsize,
  observer/.style={draw=otocObserver,line width=1pt},
  rim/.style={draw=black,line width=0.65pt},
  horizon/.style={draw=otocGreen!85,line width=0.4pt,
    dash pattern=on 4pt off 3pt},
  particleone/.style={line width=1pt,
    postaction={decorate},decoration={markings,
      mark=at position 0.22 with {\arrow{Stealth[length=7pt,width=5.5pt]}},
      mark=at position 0.77 with {\arrow{Stealth[length=7pt,width=5.5pt]}}}},
  particletwo/.style={line width=1pt,
    postaction={decorate},decoration={markings,
      mark=at position 0.22 with {\arrow{Stealth[length=7pt,width=5.5pt]}},
      mark=at position 0.77 with {\arrow{Stealth[length=7pt,width=5.5pt]}}}},
  exchange/.style={draw=otocScramblon,line width=1.15pt,
    decorate,decoration={snake,amplitude=1.65pt,segment length=7pt,
    pre length=3pt,post length=3pt}},
  energy/.style={fill=white,inner sep=2pt},
]

\coordinate (Nlow) at (-\Radius,0,-\BoundaryTime);
\coordinate (Nhigh) at (-\Radius,0,\BoundaryTime);
\coordinate (Slow) at (\Radius,0,-\BoundaryTime);
\coordinate (Shigh) at (\Radius,0,\BoundaryTime);
\coordinate (Nin) at (-\Radius,0,-\ParticleTime);
\coordinate (Nout) at (-\Radius,0,\ParticleTime);
\coordinate (Sin) at (\Radius,0,-\ParticleTime);
\coordinate (Sout) at (\Radius,0,\ParticleTime);
\coordinate (Hfront) at (0,-\Depth,0);
\coordinate (Hback) at (0,\Depth,0);

\draw[rim,densely dashed,opacity=.6]
  plot[domain=0:180,samples=70,variable=\a]
  ({-\Radius*cos(\a)},{\Depth*sin(\a)},-\BoundaryTime);

\draw[rim,solid]
  plot[domain=0:180,samples=70,variable=\a]
  ({-\Radius*cos(\a)},{\Depth*sin(\a)},\BoundaryTime);

\draw[horizon,opacity=.75]
  plot[domain=0:180,samples=100,variable=\a]
  ({-\Radius*cos(\a)},{\Depth*sin(\a)},
   {-\BoundaryTime*cos(\a)});

\draw[horizon]
  plot[domain=0:180,samples=100,variable=\a]
  ({\Radius*cos(\a)},{-\Depth*sin(\a)},
   {-\BoundaryTime*cos(\a)});

\draw[white,line width=4.3pt]
  plot[domain=0:180,samples=100,variable=\a]
  ({-\Radius*cos(\a)},{-\Depth*sin(\a)},
   {-\ParticleTime*cos(\a)});

\draw[observer] (Nlow)--(Nhigh);
\draw[observer] (Slow)--(Shigh);

\foreach \p in {Nin,Sout}{
  \fill[blue] (\p) circle[radius=2.8pt];
}
\foreach \p in {Nout,Sin}{
  \fill[red] (\p) circle[radius=2.8pt];
}

\node[anchor=south east,xshift=-5pt,yshift=-58pt,text=otocObserver]
  at (Nhigh) {South};

\node[anchor=south west,xshift=5pt,yshift=-58pt,text=otocObserver]
  at (Shigh) {North};

\draw[white,line width=5.5pt] (Hfront)--(Hback);

\draw[exchange] (Hfront)--(Hback)
  node[midway,sloped,above=5pt,text=otocScramblon,fill=white,
       inner sep=1pt,font=\footnotesize] {scramblon};

\draw[particletwo,otocRed,opacity=.8]
  plot[domain=0:180,samples=100,variable=\a]
  ({\Radius*cos(\a)},{\Depth*sin(\a)},
   {-\ParticleTime*cos(\a)});

\draw[particleone,otocBlue]
  plot[domain=0:180,samples=100,variable=\a]
  ({-\Radius*cos(\a)},{-\Depth*sin(\a)},
   {-\ParticleTime*cos(\a)});

\foreach \Time in {-\BoundaryTime,\BoundaryTime}{
  \draw[rim]
    plot[domain=0:180,samples=70,variable=\a]
    ({-\Radius*cos(\a)},{-\Depth*sin(\a)},\Time);
}


\node[blue] at (-3.7,0,-2.2) {\Large v\ };
\node[blue] at (3.7,0,2.1) {\ \Large v};
\node[red] at (-3.7,0,2.1) {\Large w};
\node[red] at (3.68,0,-2.05) {\ \Large w};

\node[text=otocGreen,fill=white,inner sep=1.5pt,font=\small]
  at (-1.80,0,.88) {horizon};

\end{tikzpicture}

\endgroup

\caption{The scattering between two particles propagating between
the north and south observer worldlines. The near horizon shock wave
interaction between the particles is mediated by a gravitational
scramblon mode. We will keep track of the impact angle and the
direction of emission and absorption of the particles.}

\label{fig:angular-otoc}
\vspace{0mm}
\end{figure}

Figure \ref{fig:angular-otoc} depicts the gravitational scattering process between two boosted particles crossing the de Sitter horizon at some  angular distance $\pphi$. The backreaction caused by the boosted particle~$W$ creates a non-trivial shockwave geometry \cite{Hotta:1992qy, Aalsma:2020aib, Chen:2026boh}
\bea\label{eq:metric-intro}
\dd s^2\is -\frac{4\,\dd x^-\dd x^+}{(1-x^-x^+)^2}
+\left(\frac \alpha{\pi}\right)^2
\biggl(\frac{1+x^-x^+}{1-x^-x^+}\biggr)^2\dd\phi^2 +4F(\phi)\delta(x^-)(\dd x^-)^2\\[3mm] & & \hspace{-12 mm}F(\phi) = \, p_+M^{-1}_{\rm{eff}}\, h_\alpha(\phi),\qquad
 h_\alpha(\phi)=-
 \cos\bigl(|\phi|- \alpha\bigr), \qquad M_{\rm{eff}}^{-1}\equiv\frac{2\pi G_N}{\sin\alpha}
 \label{eq:shock-profile-intro}
\eea
that affects the propagation and arrival time of the signal $V$. The shockwave interaction can be thought of as the exchange of a collective scramblon mode. We will consider the OTOC in the weak gravity regime with finite scramblon interaction strength and finite opening angle~$2\alpha$
\bea
G_N \to 0, \qquad G_N e^{T} = {\rm finite}, \qquad 2\alpha= 2\pi(1-4 G_N M),
\label{eq:scramblon-limit}
\eea
with $T$ the time separation between two matter signals and $M$ the observer mass.

\medskip

\subsection*{3D de Sitter shockwave amplitude} 
\vspace{-1mm}

The {kinematical variables} that specify the OTO four-point amplitude are:\footnote{
Later on and in Appendix \ref{app:dS-partial-waves} we will also introduce angular momenta $\ell_\vV$ and $\ell_\vW$ and emission/absorption angles $\varphi_\vV$ and $\varphi_\vW$ of the asymptotic matter waves.}

\noindent
1. {The time separation $T$ between the $V$ and $W$ trajectories and the scramblon energy~$Q$}\\[1.25mm]
\noindent
{2. The impact angle $\pphi$ of the two particles and the scramblon angular momentum $n$}\\[1.25mm]
\noindent
{3. The mass of the $V$ and $W$ particles, parameterized by their SL(2,$\mathbb{C}$) labels $s_\vV$ and $s_\vW$}\\[1.25mm]
\noindent
{4. The observer energies $m_i$; these can be parameterized in three practical ways
:}\\[0mm]
\bea
& &\hspace{-1cm} \boxed{ \ \,\;  m_i, \quad \ \, m_i = M + \epsilon_i \ \ \tiny{}_{\strut}^{\strut}}\ \notag\\
& &\hspace{-1cm} \boxed{\;  M,\,\omega_i \quad \   \omega_i = \epsilon_{i+1}\nspc - \epsilon_i\tiny{}_{\strut}^{\strut}}\qquad\notag \\[-25mm]
& & \hspace{3.9cm}\raisebox{-1.3cm}
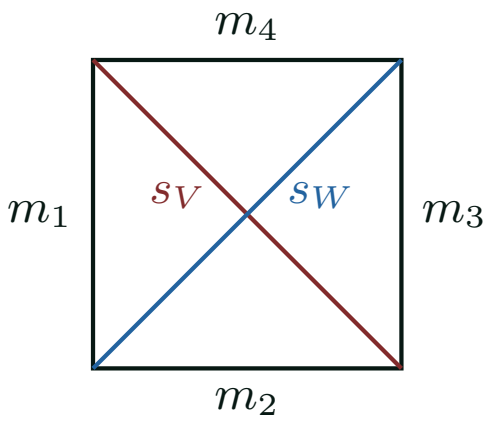
{
\begin{tikzpicture}[font=\footnotesize, \darkgreen,scale=.85]
  \coordinate (A) at (0,2.4);
  \coordinate (B) at (2.4,2.4);
  \coordinate (C) at (2.4,0);
  \coordinate (D) at (0,0);
  \draw[\darkgreen, thick] (A)--(B)--(C)--(D)--cycle;
  \draw[\darkred, thick] (A)--(C);  
  \draw[blue, thick]  (B)--(D);
  \node[anchor=west] at (2.4,1.2)
    { $m_3$};
  \node[anchor=south] at (1.2,2.4)
    { $m_4$};
  \node[anchor=north] at (1.2,0)
    { $m_2$};
  \node[anchor=east] at (0,1.2)
    { $m_1$};
  \node[\darkred] at (.7,1.35) {$s_\vV$\ \ };
  \node[blue] at (1.56,1.35) {\ \ \ $s_\vW$};
\end{tikzpicture}}~~~~~{ \boxed{ \ M,Q,\nu_i \quad \left\{\begin{array}{c}{Q= \frac{\omega_{1} + \omega_{3}}2}\\[1.5mm] {\nu_i = \textstyle{\frac{\omega_{i}+\omega_{i+1}}{2}}}\end{array}\right. \label{eq:energy-params} \Large{}_{\strut}^{\strut}}}
\eea 

\noindent
The four energy differences $\omega_i$ sum to zero, $\sum_{i} \omega_i = 0$, and so we only need $\nu_i$, $i=1,2$. 
In this paper, we allow the observer mass $M$ to be of order $1/G_N$, while all other parameters are assumed to be of order one. As noted above, the gravitational backreaction due to the heavy observer mass creates a Schwarzschild-de Sitter conical defect with opening angle $2\alpha$ \cite{Deser:1983nh}.  
 We will often parameterize the dependence on $M$ in terms of the angle $2\alpha$.

\def\hhat{\hat}
For the special case that the incoming and outgoing particle wave functions are all $s$-waves
, the explicit amplitude is given as a uniform integral over an impact angle $\phi \in [-\alpha,\alpha]$
\bea
{\cal F}_\pm(T) = 
\int_{-\alpha}^{\alpha}\!\! d\phi \; \int\! {dQ}\, e^{-2\ii  Q T}\,
{\cal F}_\pm(Q,\nspc\pphi\spc)\quad\ 
\eea
where the spectral shockwave scattering amplitude at fixed impact angle $\phi$ is given by \cite{Chen:2026boh}\footnote{Our notation slightly differs from the one used in \cite{Chen:2026boh}: $2\alpha_{\rm our} = \alpha_{\rm their}$ and $2\pi \pphi_{\rm our} = \alpha_{\rm their} \phi_{\rm their}$.}
\bea
&  & \qquad {\mathcal F}_{\pm}(Q,\phi\spc )\, =\; 
{\cal S}_\pm(Q,{\pphi})\, \Psi_{\vV}(\omega_1)\,\Psi_{\vV}(\omega_3)
\, \Psi_{\vW}(\omega_2)\, \Psi_{\vW}(\omega_4)\qquad\ 
\label{eq:scattering-operator}
\\[3mm]
\label{eq:scattering-kernel}
& & \qquad\qquad\quad {\cal S}_\pm (Q,\pphi)\,  = \,
 \spc 
 \frac{({ M_{\rm{eff}})^{2\ii  Q} \, \Gamma(2\ii  Q)\,}}{{\!\bigl(-\cos\bigl(|\pphi|\nspc -\nspc \alpha\bigr)\smpc \pm \smpc \ii 0\bigr)^{2\ii  Q}\!\!\!}} \\[3mm]
& & \, \Psi_\vV(\omega)
=\Gamma\Bigl(\mbox{\Large $\frac12-\frac{\ii\omega}{2}$}\pm \ii s_\vV\Bigr),\qquad  \Psi_\vW(\omega)=\Gamma\Bigl(\mbox{\Large $\frac12+\frac{\ii\omega}{2}$}\pm \ii s_\vW\Bigr)\,.\qquad
   \label{eq:wavefunctionv}
\eea
The cosine function in the scattering kernel \eqref{eq:scattering-kernel} is the shockwave profile  as a function of the impact angle $\phi$ between the two particles. The factors $\Psi_{j}(\omega)$ represent the incoming and outgoing particle wave functions and depend on the energy jumps $\omega$  across the particle emission and absorption vertices. 

\subsection*{Physical operators in coupled DSSYK}
\vspace{-1mm}

Our goal is to reproduce the above result from the coupled SYK model of \cite{Narovlansky:2023lfz}. Our results extend the known match for the two-point function \cite{Anninos_2012, Narovlansky:2023lfz,Goto:2026ipq} and  previous results in \cite{Verlinde:2024chords,Verlinde:2024zrh,Tietto:2025oxn,Aguilar-Gutierrez:2025hty, Narovlansky:2025dynamics, Okuyama:2025hsd,
Marini:2026zjk,Blommaert:ObserverQuantization} into the gravitational shockwave regime \eqref{eq:scramblon-limit} where $G_N$ effects become important.\footnote{Other interesting works on the connection between DSSYK and de Sitter physics include \cite{susskind2022sitterspacedoublescaledsyk,lin2022infinitetemperatureshot, rahman2024dsjtgravitydoublescaled}  and \cite{collier2025complexliouvillestring, Collier:dS3, Chandra:2026awz} on three dimensional de Sitter.}

The construction of  \cite{Narovlansky:2023lfz} starts with two microscopically identical copies of DSSYK, subject to the equal-energy constraint $
H_L=H_R$; physical operators $\mathbf{V}(t)$ should preserve the constraint. One class of physical operators introduced in \cite{Narovlansky:2023lfz} is given by a convolution product of left and right operators of shadow-paired weights $1-h$ and $h$
\begin{equation}
  \mathbf{V}(t)
    =\int\!\dd u\, V^L_{1-h}(t+u)\,V^R_h(t-u).
  \label{eq:syk-physical-operator}
\end{equation}
The relative time translation generator $H_L-H_R$ just shifts $u$ and can be absorbed by changing the integration variable. In energy space the same integral sets the energy transfers on the two sides equal.

The operators $V^L_{1-h}$ and $V_R^h$ live in different SYK models, but otherwise look like each other's shadow transform. Interpreting $V_{L}^{1-h}$ as a shadow operator $
 {V}^{1-h}(z) \equiv   
     \int d\bar z \,\frac{V^{h}(\bar z)}{(z-\bar z)^{2(1-h)}\!\!\!}$ ,
the above definition of the physical operators can be recast into the HKLL-like expression
 \cite{Goto:2026ipq}
\bea\label{eq:physical-operator-HKLL}
    \mathbf{V}(t)\is \int \d^2 z\,
    K_{h}(t;z,\bar z) 
    \,V^L_{h}(z)V^R_h(\bar z),\\[2mm]\label{eq:bulk-to-boundary-one}
    & & \hspace{-5mm} K_{h}(t;z,\bar z)\, =\, \biggl(\frac{e^t}{e^{2t}\nspc - \nspc z\bar{z}}\biggr)^{2(1-h)}\,.
\eea
Here the integration kernel can be recognized as the bulk-to-boundary propagator in $\rm{dS}_3$ between a bulk point at time $t$ on the north/south pode and a point $(z,\bar z)$ at $\mathscr{I}^+$ \cite{Goto:2026ipq}.
The above HKLL interpretation of the physical operators allows for a natural action of the SL(2,$\mathbb{C}$) de Sitter isometry group. However, doing so requires that we identify $z$ with a complexified DSSYK time \cite{Marini:2026zjk} and interpret the two DSSYK models as each other's complex conjugate. This complexification of time and the real HKLL pairing of the two models will play an important role in what follows.

The HKLL interpretation of equation \eqref{eq:physical-operator-HKLL} suggests that the product $V^L_{h}(z)V^R_h(\bar z)$ should be treated as a local operator of a fiducial 2D theory living on the complex plane (identified with the future de Sitter boundary $\mathscr{I}^+$) and that the two DSSYK models serve as the holomorphic and antiholomorphic sectors of this 2D theory. In this paper we will not attempt to derive this interpretation from a microscopic SYK model. Instead, we will adopt this prescription as a desired property of the pairing operation of the two DSSYK models and then deduce the consequences. We compute the `twisted' two point function of the physical operators \eqref{eq:physical-operator-HKLL} in a non trivial background sourced by another insertion and show that it matches the gravitational expectation. 

A second important aspect of our dictionary is that, in contrast to standard worldline holography, the map in \cite{Narovlansky:2023lfz} identifies the microscopic two-point function  $G(t_{12}) \equiv {\rm Tr}{\bigl({\blueVzero}{\blueVone}\bigr)}$ of two physical operators in the paired SYK model with the {\it anti-podal} Green function $G_A(t)$ in dS$_3$ spacetime, related to the same-sided Green function $G_S(t)$ via a $\pi$ shift in Euclidean time $G_A(t) = G_S(t\nspc +\nspc \ii  \pi)$. This dictionary indicates that the coupled SYK model should be thought of as placed halfway along the thermal half-circle that prepares the dS$_3$ vacuum state \cite{Narovlansky:2023lfz,Kim:2026jvp}.
The static patch observers are separated by an imaginary time distance $\ii\pi/2$ from the holographic screen. In \cite{Narovlansky:2023lfz}, two imaginary-time-shifted operators $\tdb{\mathbf{V}_+(t)}\!= \!\tdb{\mathbf{V}(t+\frac{\ii\pi}{2})}$ and $\tdb{\mathbf{V}_-(t)}\!= \!\tdb{\mathbf{V}(t-\frac{\ii\pi}{2})}$ were introduced and interpreted as local operators that respectively create a particle on the north or south pole, or annihilate a particle on the south and north poles:
\bea
{\ \ \begin{aligned} G_{\tb{\rm v}}
(t_{24}) \! &\; = \, \spc  {\rm Tr}{\bigl( {\tb{{\mathbf V}_+(t_4}}})
       { \tb{{\mathbf V}_-(t_2)}}\bigr)  \,
       = 
       \quad \ \raisebox{-4mm}
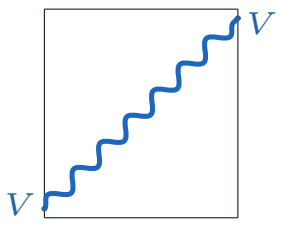
{\begin{tikzpicture}[xscale=.32,yscale=.3]
\draw[font=\tiny] (6.5,2.5) node {\tb{$V$}};
\draw[font=\tiny] (1.5,-1.5) node {\tb{$V$}};
\draw[very thin,\darkgreen] (2,-1.8) -- (6,-1.8);
\draw[very thin,\darkgreen] (2,2.8) -- (6,2.8);
\draw[very thin,\darkgreen] (2,-1.8) -- (2,2.8);
\draw[very thin,\darkgreen] (6,-1.8) -- (6,2.8);
\draw[particle] (2,-1.6) -- (6,2.6);
    \fill[blue] (6,2.6) circle[radius=1.75pt];
    \fill[blue] (2,-1.6) circle[radius=1.75pt];
\end{tikzpicture}}\\[2mm]
     G_{\tred{\rm w}}(t_{13})  & = \spc  {\rm Tr}{\bigl( {\tred{{\mathbf W}_-(t_3)}}
       { \tred{{\mathbf W}_+(t_1)}}\bigr)  }
       = 
      \quad \raisebox{-8mm}
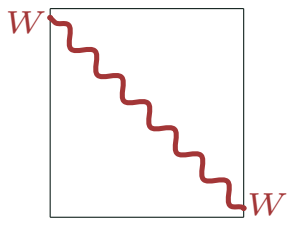
{
 \begin{tikzpicture}[xscale=.32,yscale=.3]
    \draw[font=\tiny] (6.5,-1.5) node {\tred{$W$}};
\draw[font=\tiny] (1.5,2.5) node {\tred{$W$}};
\draw[very thin,\darkgreen] (2,-1.8) -- (6,-1.8);
\draw[very thin,\darkgreen] (2,2.8) -- (6,2.8);
\draw[very thin,\darkgreen] (2,-1.8) -- (2,2.8);
\draw[very thin,\darkgreen] (6,-1.8) -- (6,2.8);
\draw[particletwo] (6,-1.6) -- (2,2.6);
    \fill[red] (6,-1.6) circle[radius=1.75pt];
    \fill[red] (2,2.6) circle[radius=1.75pt];
\end{tikzpicture}} \end{aligned}\ }
\eea
 As shown in \cite{Kim:2026jvp} this alternative holographic dictionary makes it possible to incorporate anti-scrambling behavior without necessarily breaking the unitarity of an underlying theory. This opens the possibility that there exists a dual quantum system that reproduces the de Sitter OTOC.

\bigskip

\subsection*{Organization}

The remainder of this paper is organized as follows. In section \ref{sec:dS-OTOC} we summarize some properties of the time-ordered and out-of-time ordered amplitudes in 3D de Sitter gravity. We show how the scattering amplitude can be decomposed in terms of partial waves. The decomposition involves extending the horizon to a full $2\pi$ circle, independent of whether the spacetime has a deficit angle.
In section \ref{sec:syk-tocs-otocs}, we give a brief review of the SYK correlators and OTOC. In section \ref{sec:paired-syk-model} we introduce the paired SYK model, defined by taking two microscopically identical SYK models and imposing the equal energy constraint.
We then show that the correlation functions of suitable (HKLL-type) physical operators that commute with this constraint exactly reproduce the time ordered observer-anchored de Sitter correlators, including recoil effects. Next we follow the clues from gravity to specify our definition of the OTOC in the paired SYK model, 
and show that it exactly matches the gravity result \eqref{eq:scattering-operator}-\eqref{eq:wavefunctionv} to all orders in the scramblon expansion.
In section \ref{sec:conclusion} we collect our concluding remarks. Appendices \ref{app:twisted-syk-correlator} and \ref{app:dS-partial-waves} describe some geometric details of our dictionary.

\bigskip
\bigskip

\pagebreak

\bigskip
\bigskip
\bigskip

\bigskip
\bigskip

\section{De Sitter shockwave amplitude} \label{sec:dS-OTOC}
\vspace{-1mm}

The shockwave geometry has a non-trivial angular profile and thus the scramblon interaction transfers a non-zero amount of angular momentum. As a result, the angular momentum of the matter waves at the observer location and at the horizon become distinct notions. This has an effect on the holographic dictionary. To discern this effect, we now briefly study the decomposition of the de Sitter OTOC in terms of matter waves with given angular momentum by first considering the integrand ${\mathcal F}_\pm(T,\phi)$ of the scattering amplitude with given impact angle $\phi$ and then performing a Fourier series expansion. 

\def\fp2{\mbox{\Large $\frac{\pi}{2}$}}

\def\fip2{\mbox{\Large $\frac{\ii  \pi}{2}$}}

The two s-wave OTOC amplitudes ${\mathcal F}_\pm(T)$ correspond to the two $\ii 0$-prescriptions in~\eqref{eq:scattering-kernel}, and are related via a $\pi$-shift in the time coordinate via
\bea
\label{eq:basic-otoc}
\textstyle {\mathcal F}_+(T) \is \textstyle {\mathcal F}_-\bigl(T\nspc + \nspc {\ii  \pi}\bigr) .
\eea 
It is helpful to introduce a third OTOC amplitude that interpolates between  $\mathcal F_+$ and $\mathcal F_-$ via
\bea
\label{eq:basic-otoc}
{\mathcal F}_{\rm OTOC}(T) \is
{\mathcal F}_+\Bigl(T\nspc - \nspc \fip2\Bigr)\, = \, \textstyle {\mathcal F}_-\bigl(T\nspc + \nspc \fip2\bigr) .
\eea 
We will call this the basic OTOC. We propose that ${\cal F}_{\rm OTOC}$ can be identified with the microscopic correlator. This putative identification is supported by the result of \cite{Kim:2026jvp} that ${\cal F}_{\rm OTOC}$ satisfies the required positivity bound, provided the screen is displaced relative to the location of the observers by an imaginary time shift of $\pm\ii \pi/2$.  Note, however, that due to this imaginary time-shift, the basic OTOC ${\mathcal F}_{\rm OTOC}$ does not correspond to an observer anchored amplitude. Instead, it is naturally viewed as the OTOC on a holographic screen that sits on the horizon halfway between an anti-podal pair of observers.

\medskip

\subsection{Horizon amplitude and angular momentum}
\label{subsec:horizon-otoc}
Combining the above two remarks, we should anticipate that angular momentum, and therefore the s-wave projection, may mean something different depending on whether we measure the angular momentum at the observer or at the horizon. 
The shockwave has a non-trivial angular profile and the scramblon interaction transfers  non-zero angular momentum $n$. Suppose we divide the total shockwave geometry into two equal half-spacetimes separated by the horizon. By symmetry, we should then also divide the scramblon interaction into two halves.  Geometrically, each half encodes the shockwave shift between the north or south patch to an intermediate horizon frame. A scattering process between two s-waves at the poles then involves an intermediate horizon wave with non-zero angular momentum. Conversely, if we impose that the horizon mode has zero angular momentum, then the exchange of a scramblon mode with angular momentum $n$ would necessarily produce north and south pole modes with angular momentum~$\pm n/2$.

\begin{figure}[t]
\centering
\begin{tikzpicture}[rotate=90, font=\normalsize, xscale=1.42,yscale=-1.67,
  line cap=round, line join=round,
  equator/.style={gray!48,dash pattern=on 3pt off 3pt,line width=.65pt},
  trajectoryv/.style={blue,line width=1pt},  
  trajectoryw/.style={red,line width=1pt},
  angle/.style={purple!90!blue,line width=1pt},
  scramblon/.style={purple,line width=1pt,decorate,
    decoration={snake,amplitude=1pt,segment length=7pt,
      pre length=2pt,post length=2pt}}
]
\def\R{3.15} 
\def\b{.4}
\def\tilt{0}
\def\poleheight{2.20}
\def\tv{245}
\def\tw{295}
\pgfmathsetmacro{\ct}{cos(\tilt)}
\pgfmathsetmacro{\st}{sin(\tilt)}
\coordinate (O) at (0,0);
\coordinate (N) at (0,3);
\coordinate (S) at (0,-3);
\coordinate (v) at
  (-1.2,0);
\coordinate (w) at
  (1.2,0);
  \coordinate (v0) at
  (-1.8,0);
\coordinate (w0) at
  (1.8,0);
\coordinate (v1) at
  (-1.2,.4);
\coordinate (w1) at
  (1.2,.4);
\coordinate (v2) at
  (-1.2,-.4);
\coordinate (w2) at
  (1.2,-.4);
\draw[equator] (w2)--(v2);
\draw[trajectoryw] (N)--(w1)--(w2); 
\draw[trajectoryv] (N)--(v1)--(v2); 
\draw[scramblon,rotate=\tilt]
  ({.9*\R*cos(\tv)},{-\b*sin(\tv)})
  arc[start angle=\tv,end angle=\tw,x radius=.9*\R,y radius=0];
\node[above =0pt,red] at (w) {\ ${\ell}_\vW\!+\! {n}$};
\node[below =0pt,blue] at (v) {${\ell}_\vV\!-\! {n}$};
\node[above=1.5pt,red] at (N) {${\ell}_\vW$};
\node[below=1.5pt,blue] at (N) {${\ell}_\vV$};
\node[right=18pt] at (0,0) {\textcolor{purple!80!blue}{\Large $\frac n 2$}};
\foreach \p in {N} \fill (\p) circle[radius=2pt];
\foreach \p in {v1,w1,v2,w2} \fill (\p) circle[radius=.5pt];
\node[right=4.5pt] at (N) {$N$};
\node[right=115pt,gray,yshift=-24,rotate=90] at (S) {\small ${}$~horizon};
\node[right=150pt,purple,yshift=-24,rotate=90] at (S) {\footnotesize \smpc scramblon};
\end{tikzpicture}
\vspace{-0mm}
\caption{The North patch half of the shockwave scattering amplitude. The $V$ and $W$ particle trajectories interact via the exchange of a scramblon mode while crossing the horizon. The scramblon imparts angular momentum to the trajectories and changes the value of the angular momentum variables $\ell_\vV$ and $\ell_\vW$ of the matter waves by a proportional amount. The dotted line indicates the location of the holographic screen. The horizon value of $\ell_\vV$ and $\ell_\vW$ differs from their values at the observer location. }
\vspace{-0mm}
\label{fig:angular-momentum-transfer}
\end{figure}
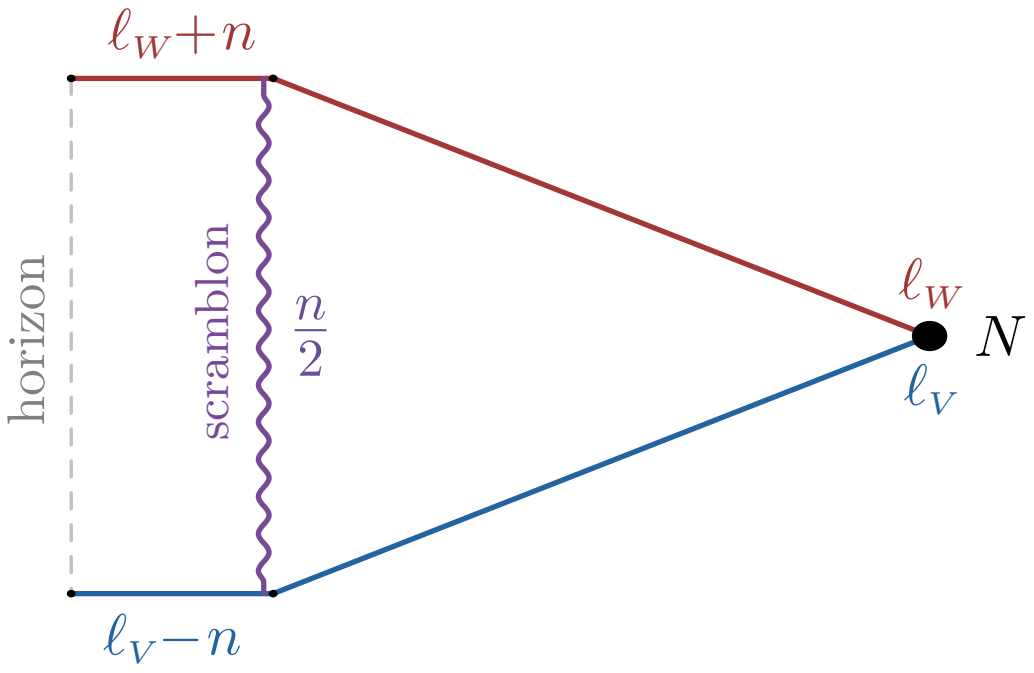

Figure \ref{fig:angular-momentum-transfer} illustrates the mechanism. The horizon  screen splits the spacetime into two equal parts and the scramblon mode is evenly divided between the two halves. Its angular momentum transfer affects the direction of the two matter trajectories and creates a deflection angle $\varphi$, which in the Fourier domain amounts to a quantized shift in the matter angular momentum $\ell_j$ proportional to the scramblon angular momentum. Equations supporting this interpretation are given in Appendix \ref{app:dS-partial-waves}. 

\def\bss{{\boldsymbol{s}}}

To account for this effect, we temporarily promote the 
OTOC amplitude to an operator valued scattering matrix, as follows.
Let $\hat{\ell}_\vV$ and $\hat{\ell}_\vW$ denote the quantized angular momentum of the $V$ and $W$ particles. 
The impact angle $\hat{\phi}$ by definition does not commute with the angular momentum of the matter particles.
Our partial wave analysis in Appendix \ref{app:dS-partial-waves} implies that $\hat{\phi}$, $\hat{\ell}_\vV$ and $\hat{\ell}_\vW$ have non-trivial commutators 
\bea
[\spc \hhat{\phi}, \hhat{\ell}_\vV\spc ] = -
[\spc \hhat{\phi}, \hhat{\ell}_\vW\spc ] = {\ii}.
\eea
Hence a scramblon mode $e^{\ii n \hat{\phi}}$ will shift the eigenvalues of $\hat{\ell}_\vV$ and $\hat{\ell}_\vW$ by $\pm n$ units.

Let $\widehat{F}(Q)$ denote the operator valued OTOC amplitude obtained by replacing $\phi$, $\ell_\vV$ and $\ell_\vW$ in equations \eqref{eq:scattering-operator}-\eqref{eq:wavefunctionv} by their non-commutative versions, keeping the ordering as displayed.
We can think of the scattering matrix as a factorized form of the shockwave amplitude that allows us to project onto states with given angular profile at the observer locations and at the horizon. For our $s$-wave OTOC, we would like to project both onto the $s$-wave.
Let $|0\rangle\langle 0 |$ denote the projection onto the $s$-wave 
\bea
\hhat{\ell}_\vV|\smpc 0\smpc \rangle = 0, \ \qquad\ \ 
\hhat{\ell}_\vW |\smpc 0\smpc\rangle = 0,
\eea
and let $\Pi_\alpha$ denote the uniform projection onto the physical range of the impact angle
\bea
{\Pi}_a\, =\, \int_{-\alpha}^{\alpha}\frac{d\phi}{2\pi}\; |\phi\rangle\langle \phi | 
\eea
with $|\phi\rangle$ the eigenstate of the $\hat{\phi}$ operator. 

\pagebreak

We can then define two different $s$-wave projections of the operator valued scattering amplitude, depending on where we impose the two projections
\bea
\qquad {\mathcal F}({Q,\nspc \alpha,\bss }) \is \langle\smpc \bss\smpc |\spc  \Pi_\alpha \spc \widehat{\mathcal F}(Q) \spc |\smpc \bss\smpc \rangle, \qquad \quad (\mbox{observer $s$-wave})
\label{eq:pole-s-wave}
\\[3mm]
\qquad \widetilde{\mathcal F}({Q,\nspc \alpha,\bss }) \is \langle\smpc\bss \smpc |\spc \widehat{\mathcal F}(Q) \spc  \Pi_\alpha \spc  |\smpc \bss\smpc \rangle,\qquad \quad\ (\mbox{horizon s-wave})
\label{eq:horizon-s-wave}
\eea 
In the top equation \eqref{eq:pole-s-wave}, we can immediately evaluate the spin variables $\hat{\ell}_\vV$ and $\hat{\ell}_\vW$ and replace them by their classical values. The resulting amplitude then matches the $s$-wave scattering amplitude obtained in \cite{Chen:2026boh}. We will call this amplitude the observer s-wave OTOC. 
In the bottom equation \eqref{eq:horizon-s-wave}, on the other hand, the  $\hat{\ell}_\vV$ and $\hat{\ell}_\vW$ first need to pass through the scattering kernel $S(Q,\hat{\phi})$ before they can be set to their classical value. Both spin operators $\hat{\ell}_j$  will thus get shifted by an amount proportional to the angular momentum transfer due to the scramblon.
We will interpret the second amplitude as the horizon $s$-wave amplitude. 

\medskip

\subsection{Shockwave profile and a fake circle} 

\vspace{-1mm}

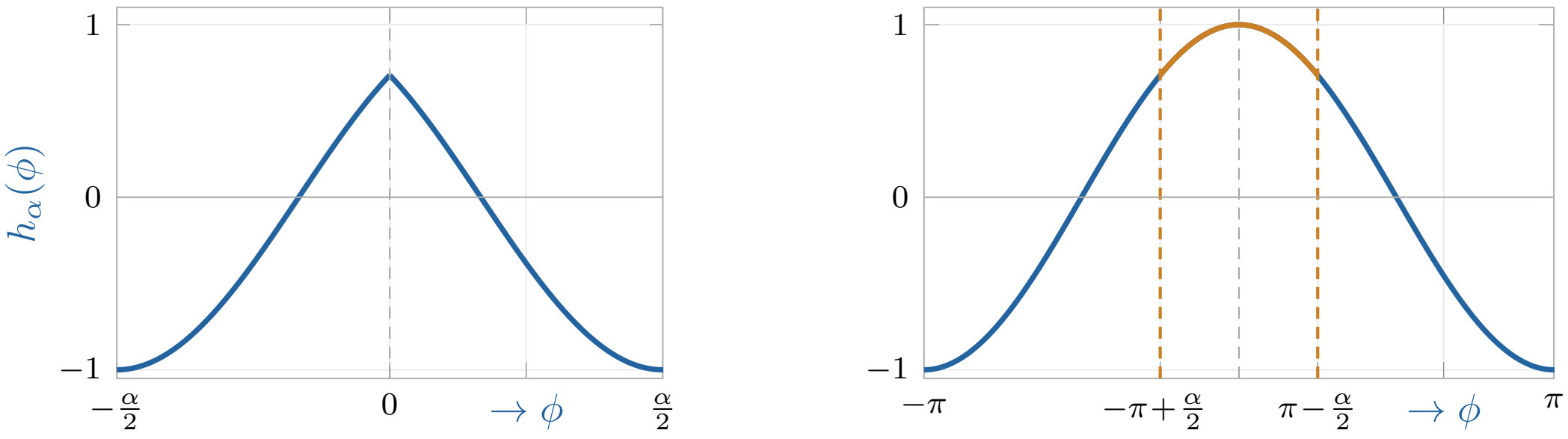
\begin{figure}[hbtp]
\begin{center}
\begin{tikzpicture}
\begin{axis}[
width=0.5\linewidth,height=5.0cm,yscale=.96,xscale=.78,
 xmin=-2,xmax=0,ymin=-1.05,ymax=1.1,
 axis lines=box,axis line style={gray!60},
  xtick={-2,-1,-.5,0},
 ytick={-1,0,1},grid=major,
 grid style={gray!15},ylabel={\tb{$h_\alpha(\phi)$}},
 xticklabels={$-\frac{\alpha}{2}$,$0$,{\small \tb{$\rightarrow \phi$}},$\frac{\alpha}{2}$,\pi$},
 label style={font=\small},tick label style={font=\scriptsize},
 legend style={at={(0.5,1.04)},anchor=south,draw=none,
   legend columns=3,font=\scriptsize,column sep=13pt},
 clip=true,samples=161]
 \addplot[blue,line width=1.35pt,domain=-1:1] {-cos(180*0.75*x)};
 \addplot[blue,line width=1.35pt,domain=-2:-1,forget plot] {-cos(180*0.75*(x+2))};
 \addplot[purple,line width=1.35pt,domain=1:2,forget plot] {-cos(180*0.90*(x-2))};
 \draw[gray!70,densely dashed] (axis cs:-1,-1.05)--(axis cs:-1,1.1);
 \draw[gray!70,densely dashed] (axis cs:1,-1.05)--(axis cs:1,1.1);
 \draw[gray!65] (axis cs:-2,0)--(axis cs:2,0);
\end{axis}
\end{tikzpicture}~~~~~~~~~~
\begin{tikzpicture}[font=\scriptsize]
\begin{axis}[
width=0.5\linewidth,height=5.0cm,yscale=.96,xscale=.9,
 xmin=-2,xmax=0,ymin=-1.05,ymax=1.1,
 axis lines=box,axis line style={gray!60},
 xtick={-2,-1.25,-.75,-.35,0},
  xticklabels={$-\pi$, $-\pi\! +\! \frac{\alpha}{2}\ $,$\pi \!-\! \frac{\alpha}2$,{\small \tb{$\rightarrow \phi$}},$\pi$},
 ytick={-1,0,1},grid=major,
 grid style={gray!15},ylabel={},
 label style={font=\small},tick label style={font=\scriptsize},
 legend style={at={(0.5,1.04)},anchor=south,draw=none,
   legend columns=3,font=\small,column sep=13pt},
 clip=true,samples=161]
 \addplot[blue,line width=1.35pt,domain=-1:1] {-cos(180*x)};
 \addplot[blue,line width=1.35pt,domain=-2:-1,forget plot] {-cos(180*(x+2))};
  \addplot[gold,line width=1.35pt,domain=-1.25:-.75] {-cos(180*(x+2))};
 \draw[gray!70,densely dashed] (axis cs:-1,-1.05)--(axis cs:-1,1.1);
 \draw[gray!70,densely dashed] (axis cs:1,-1.05)--(axis cs:1,1.1);
  \draw[gold,thick,densely dashed] (axis cs:-.75,-1.05)--(axis cs:-.75,1.1);
 \draw[gold,thick,densely dashed] (axis cs:-1.25,-1.05)--(axis cs:-1.25,1.1);
 \draw[gray!65] (axis cs:-2,0)--(axis cs:2,0);
\end{axis}
\end{tikzpicture}~~~~${}$
\caption{Completing an incomplete cosine adds a fake segment to the circle.}
\label{fig:cosine}
\end{center}
\vspace{-3mm}
\end{figure}

It will be helpful to decompose the shockwave amplitude into partial waves labeled by quantized angular momenta defined relative to the North and South observer locations. Since we include backreaction due to the observer's mass $M$, the total opening angle is $2\alpha < 2\pi$. Correspondingly, the shockwave profile $h(\phi)$ given in \eqref{eq:shock-profile-intro} only extends over part of the $2\pi$ circle. We can therefore look for two different ways to impose angular momentum quantization or introduce a Fourier series expansion of $h(\phi)$. 
Following the treatment of the fake circle in DSSYK \cite{Lin_2023}, we will write $h_\alpha(\phi)$ in terms of coordinates that cover the full $2\pi$ circle as shown in figure \ref{fig:cosine}.

To connect the shockwave profile  with the above description in terms of the scattering kernel, let us look for a convenient way to decompose the angular amplitude in terms of partial waves. As shown in figure \ref{fig:cosine}, the angular shock wave profile $h_\alpha(\phi)$ looks like an incomplete cosine. We can formally extend the profile to include a `fake' region, and write  $h_\alpha(\phi)$ as an ordinary cosine function of the full $2\pi$ circle. This is an allowed replacement, as long as we keep in mind that the final $\phi$-integral runs over the restricted range.

\medskip
\medskip

\pagebreak

\begin{figure}[t]
\centering
${\small \begin{array}{c}
{\ \cos \textstyle {\theta_{12}} = \, \cos(\textstyle |\pphi|\nspc-\nspc 
\alpha
) \ }\\[2.5mm]
{2\theta_1 =  \nspc -\nspc  |\pphi| \nspc - \pi\nspc + \nspc 
\alpha} \\[2.5mm]
{2\theta_2 \spc = \textstyle \nspc  |\pphi| +  \pi\nspc  -\nspc
\alpha \ \ \, } \end{array}}$ \qquad \quad
\raisebox{-2.2cm}{\begin{tikzpicture}[scale=2]
  \coordinate (W1) at (25:1.05);
  \coordinate (W3) at (205:1.05);
  \coordinate (W1b) at (155:1.05);
  \coordinate (W3b) at (335:1.05);
  \coordinate (V2) at (45:1.03);
  \coordinate (V4) at (315:1.03);
  \draw[gold,line width=1pt] (335:1.03)
    arc[start angle=335,end angle=385,radius=1.03];
  \draw[gold,line width=.3pt,<->, >=Stealth] (334:1.03)
    arc[start angle=334,end angle=386,radius=1.03];
  \draw[gold,line width=1pt] (155:1.03)
    arc[start angle=155,end angle=205,radius=1.03];
  \draw[gold,line width=.3pt,<->, >=Stealth] (154:1.03)
    arc[start angle=154,end angle=206,radius=1.03];
    \draw[green, dotted,line width=1pt] (V2)--(V4);
  \draw[blue,opacity=1,dashed,line width=.5pt  ] (W1)--(W3);
  \draw[blue,opacity=1,dashed,line width=.5pt  ] (W1b)--(W3b); 
  \draw[blue!80!black,line width=1pt] (25:1.03)
    arc[start angle=25,end angle=155,radius=1.03];
  \draw[blue!80!black,line width=.35pt,<->, >=Stealth] (204:1.03)
    arc[start angle=204,end angle=336,radius=1.03];
  \draw[blue!80!black,line width=.35pt,<->, >=Stealth] (24:1.03)
    arc[start angle=24,end angle=156,radius=1.03];
  \draw[blue!80!black,line width=1pt] (205:1.03)
    arc[start angle=205,end angle=335,radius=1.03];
  \foreach \a in {45} \draw[thick,green,fill=white] (\a:1.03) circle (.5pt) node[above right] {\small ${\theta_2}$};
  \foreach \a in {315} \draw[thick,green,fill=white]  (\a:1.03) circle (.5pt) node[below right] {\small ${\theta_1}_{\strut}$};
  \node[blue,align=center] at (0,-1) {\footnotesize physical\\[-.1mm]  $\alpha$};
  \node[blue,align=center] at (0,1) {$\alpha$\\[-.1mm] \footnotesize physical};
  \node[gold,align=left,anchor=west] at (1.0,0.0) {\footnotesize \ fake\\[-.5mm] \small $\pi\nspc - \nspc \alpha$};
  \node[gold,align=left,anchor=east] at (-1.0,0.0) {\footnotesize\ fake\\[-.5mm] \small $\pi \nspc -\nspc \alpha$};
\end{tikzpicture}}
\caption{The fake circle description of the de Sitter horizon extends the angular range of $\phi$ to a full $2\pi$ interval, but divides the circle into a physical and a fake region. The shockwave profile is a cosine with $2\pi$ periodicity; on the physical domain, it has a cusp at $|\phi|=0$.}
\label{fig:ds-circle}
\end{figure}
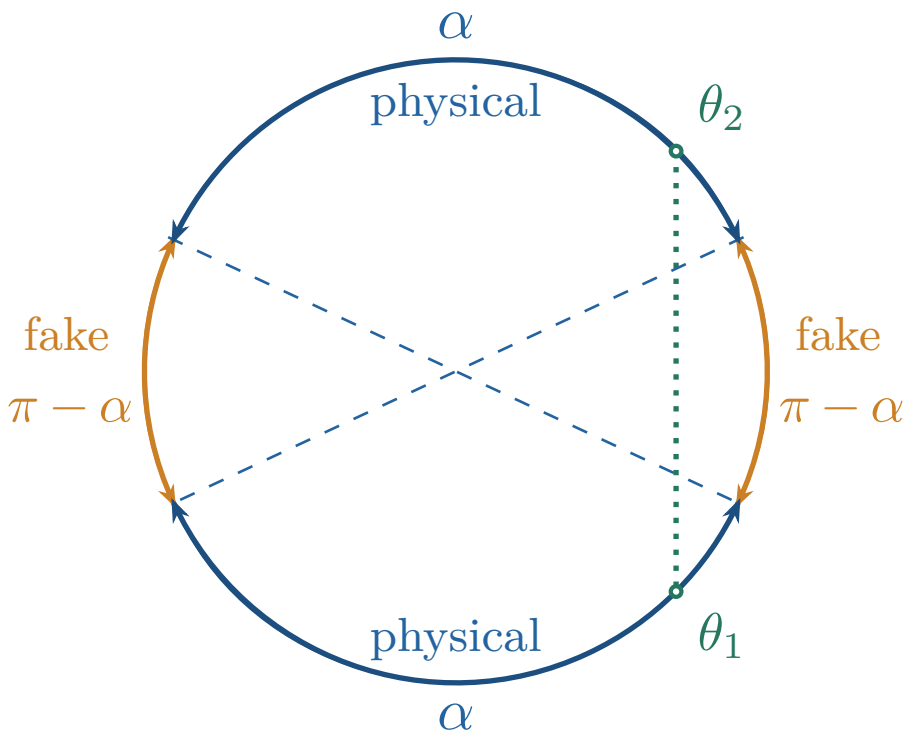
To avoid proliferation of notation, we will continue to use $\phi$ as our fake circle coordinate and simply remove the absolute value and replace $h_\alpha(\phi)$ by a shifted full cosine function
and do our Fourier decomposition in terms of angular momentum modes on the full $2\pi$-circle. This yields the partial wave of the OTOC scattering amplitude with fixed spectral labels\footnote{The two $s$-wave OTOC in \eqref{eq:basic-otoc} at fixed angle $\phi$ can be written as $\mathcal{F}_{\pm}(T,\phi)=\mathcal{F}(T\pm \ii \pi/2, \phi\pm\pi/2)$.\label{footnote:shifts}} 
\bea\label{eq:partialwave-integral}
{\mathcal F}(T,\nspc\phi) \is \sum_{n\in \mathbb{Z} }\int {\d Q} \, e^{2\ii QT + \ii n \phi}
S_{n}(Q) \, \Psi_{\vV}(\omega_1) \, \Psi_{\vV}(\omega_3) \Psi_{\vW}(\omega_2)\,\Psi_{\vW}(\omega_4) \,,
\\[3mm]
& & \qquad
{\cal S}_n (Q) \, =\,  
\bigl(2M_{\rm{eff}}\bigr)^{2\ii  Q}  \frac{\Gamma\bigl(\spc  n/2+\ii Q\spc\bigr)}{\Gamma\bigl(1\nspc+\nspc n/2-\ii Q\spc\bigr)}\,  {\large{}^{\strut}} {\Large{}_{\strut}}\,.\label{eq:sn-partial-wave}
 \eea
 It is reasonable to interpret $S_n(Q)$ as the partial wave of the scramblon exchange diagram with given energy and angular momentum transfer.\footnote{While finishing this paper, we were informed of upcoming work with related results in \cite{Jeevan}.}

This procedure is strongly reminiscent of the treatment of the finite temperature two-point function in the double scale SYK model \cite{Lin_2023}. As we will see in the following sections, this similarity is not coincidental. There are indeed several parallels. On the SYK side, the fake circle is a way to incorporate the mismatch between the apparent $2\pi$ periodicity of the Green function and the actual inverse temperature $\beta$. 
The same mismatch also leads to sub-maximal chaos: the Lyapunov exponent (determined by the $2\pi$ periodicity) is less than $1/\beta$. On the Schwarzschild-Sitter side, there is a mismatch between the fact that the static patch observer always measures an inverse temperature of $2\pi$ and Lyapunov exponential $e^T$, while the angular coordinate experiences an opening angle $2\alpha < 2\pi$. While $T$ and $\phi$ are different coordinates, via the SL(2,$\mathbb{C}$) action, they are naturally treated as real and imaginary parts of a single complex coordinate. Indeed, SL(2,$\mathbb{C}$) spin is quantized in integer units, and thus should be viewed as angular momentum associated to the full $2\pi$-circle.

\section{SYK correlators}
\label{sec:syk-tocs-otocs}

\vspace{-1mm}

The SYK model describes $N$ Majorana fermions $\psi_i$ with a random $p$-body Hamiltonian $H=J\psi^p$ \cite{Sachdev_1993, kitaev2015simple, Maldacena-Stanford2016}. In the double scaling limit, $N,p\to\infty$ with $\lambda=2p^2/N$ fixed, the model is exactly solvable \cite{Berkooz:2018jqr, Lin_2022}. For the thermal correlators we will use the bilocal action \cite{Lin_2023,goel2023semiclassicalgeometrydoublescaledsyk}
\bea
    I \is \frac{1}{8\lambda}\int_0^\beta d\tau_1d\tau_2\, \left(\partial_1\sigma\partial_2\sigma-4e^{\sigma}\right).
    \label{eq:liouaction}
\eea
 Here $\tau_{1,2}$ are Euclidean times on the thermal SYK circle, and $\sigma(\tau_1, \tau_2)=\sigma(\tau_2, \tau_1)$ is a bilocal dynamical mean field defined via
\begin{equation}
   \text{sgn}(\tau_{12})\Bigl(1+
   {\mbox{\Large $\frac{1}{p}$}}\, \sigma(\tau_1,\tau_2)\Bigr)=\frac{1}{N}\sum_{i=1}^N\psi_i(\tau_1)\psi_i(\tau_2).\label{eq:sigma-bilinear} 
\end{equation}
Note that $\sigma(\tau, \tau)=0$. Matter operators can be expressed in terms of the field $\sigma$ as
\bea
     {V} = K_{i_1, \dots, i_{p'}}\;\psi_{i_1}\dots \psi_{i_{p'}} , \qquad \wick{\c1{V(\tau_1)}\c1{V(\tau_2)}} \is e^{h \sigma(\tau_1,\tau_2)}, \qquad p' = h p 
     \label{eq:matterop}
 \eea
with $K_{i_1,\ldots,i_{p'}}$ Gaussian random couplings. The Hamiltonian is itself an operator of the form \eqref{eq:matterop}, with $p'=p$, $h=1$ and couplings $J_{i_1,\ldots,i_p}$.
Given the symmetry $\sigma(\tau_1, \tau_2)=\sigma(\tau_2, \tau_1)$ and the periodicity $\tau_{1,2}\sim \tau_{1,2}+\beta$, the DSSYK kinematic space can be restricted to $\tau_1>\tau_2$ and has the topology of a M\"obius strip.

The DSSYK correlators have a simple description in energy space \cite{Berkooz:2018jqr}. In a thermal trace, a chord joins the two insertions whose random couplings are contracted. A crossing of two Hamiltonian chords has weight $\sfq=e^{-\lambda}$. The same rules follow by expanding the exponential interaction term of the bi-local field. After summing the Hamiltonian chords, each segment between matter insertions carries a spectral label, and each endpoint of a matter chord supplies a vertex. We have collected the resulting rules in table \ref{table:one} below. 
The edge and vertex weights are expressed in terms of $\sfq$-Gamma functions.
The $\sfq$-Gamma functions reduce to ordinary Gamma functions in the $\sfq = e^{-\lambda} \to 1$ limit unless one of the arguments scales as $1/\lambda$.

\subsection*{Two-point function}
\def\rr{{r}}

The DSSYK two point function can be written in terms of the bilocal field as
\bea
 G_{12} \is  {\text{Tr}\left(V(\tau_1) V(\tau_2) e^{-\beta H}\right)} = \braket{e^{h \sigma(\tau_1,\tau_2)}}.
\eea
In the $\lambda\to 0$ limit, we can use large $N$ factorization and the classical saddle point for $\sigma$ to solve for $G_{12}$.
Varying the action produces the Liouville equation $
    \partial_1\partial_2\sigma+2e^{\sigma}=0.$  The unique solution with boundary condition $\sigma(\tau,\tau)=0$ reads
\bea
G_{12} = \biggl(\frac{\cos\frac{\pi v}{2}}{\cos\bigl(|u_{12}|-\frac{\pi v}{ 2}\bigr)}\biggr)^{\! 2h} , \qquad \frac{\pi v}{\beta} =\cos\frac{\pi v}{2}, \qquad u_i = \frac{\pi v }{\beta} \tau_i\,.
    \label{eq:twopointfunction}
\eea
The function $G_{12}$ looks $2\pi$ periodic in $u_{12}$. However, the physical interval is given by
\begin{equation}\label{eq:u-domain}
    |u_{12}| < \pi v.
\end{equation}
On the physical interval the shifted cosine takes the same value at separations $\tau$ and $\beta-\tau$, as required by the KMS condition with inverse temperature $\beta$. The restriction \eqref{eq:u-domain}  is known as the fake circle phenomenon. 

Normally, one considers only local operators with real scale dimension $h$. However, we can consider more general two- or higher point functions of bilocal operators of the form 
\bea\label{eq:bilocal-operator}
\wick{\c1{V(u_1)}\c1{V(u_2)}} = e^{h \sigma(u_1,u_2)}
\eea
where $\sigma(u_1,u_2)$ denotes the bilocal operator \eqref{eq:sigma-bilinear} and where $h = \frac 1 2 + \ii s$ with $s\in \mathbb{R}$. In this way, we can consider operators that transform under general SU(1,1) principal series representations. Moreover, when the weight $s$ becomes of order $1/\lambda$, the bilocal insertion leads to non-trivial backreaction on the Wick contractions of other operators that can be compared with gravity \cite{Streicher:2019wek,maldacena2018eternaltraversablewormhole,Marini:2026zjk}.

\subsection*{Twisted 2-point function}
\vspace{-1mm}
Consider two $V$ insertions in the background of a heavy pair $W$. 
In the semiclassical limit the $W$ contraction acts as a source for the bilocal field \cite{Streicher:2019wek}.
\bea
\Bigl\langle \wick{\c2{V(u_1)} \c1{W(u_3)} \c2{V(u_2)} \c1{W(u_4)}} \Bigr\rangle
\ \ =\ \   \raisebox{-1.5cm}{\begin{tikzpicture}[scale=1.2]
\draw[\darkblue,thick] (3,0) circle (1.12);
\draw[\darkred,fill=\darkred] (2.21,-.79) circle (.02);
\draw[\darkred,fill=\darkred] (3.79,.79) circle (.02);
\path[draw=\darkred,thick,->] (2.2,-.8) -- (3.25,.25);
\path[draw=\darkred,thick] (3.05,.05) -- (3.8,.8);
\draw[\darkgreen,fill=\darkgreen] (3.79,-.795) circle (.02);
\draw[\darkgreen,fill=\darkgreen] (2.21,0.79) circle (.02);
\draw[\darkgreen,decorate, decoration={snake, segment length=1.9mm, amplitude=.5mm}] (3.10,-.10)  -- (2.22,.78);
\draw[\darkgreen,decorate, decoration={snake, segment length=1.9mm, amplitude=.5mm},<-] (3.10,-.10)  -- (3.8,-.8);
\draw[\darkgreen] (2.2, .92) node[anchor=base east] {\footnotesize $V(u_2)$};
\draw[\darkred]   (3.80, .92) node[anchor=base west] {\footnotesize $W(u_4)$};

\draw[\darkred]   (2.2,-.93) node[anchor=base east] {\footnotesize $W(u_3)$};
\draw[\darkgreen] (3.8,-.93) node[anchor=base west] {\footnotesize $V(u_1)$};
\end{tikzpicture}}\qquad
\eea
In the configuration as shown, the four-point function becomes the twisted two-point function 
\bea
\label{eq:twisted-twop}
{\mathcal F}(u_1,u_2)  \is  \bigl\langle V(u_1)V(u_2)\bigr\rangle_\rr 
\, \equiv\,  \Bigl\langle V(u_1)V(u_2)e^{\frac{2\ii \rr}{\lambda}\hat\sigma(u_3, u_4)}\Bigr\rangle.
\eea
Here $r$ parametrizes the weight of the heavy operator via $2r_j = {\lambda} s_j$ and $h_j = \textstyle \frac 1 2 + \ii s_j $.
The insertion of the heavy bilocal operator adds a delta-function source to the Liouville equation.
 Setting $u_4=-u_3$, Streicher's solution \cite{Streicher:2019wek} in a crossed configuration takes the form\footnote{Here we write the result in the  limit that will be relevant later, where the twist $r$ is weak and the heavy insertions are antipodal.}
\bea
{\mathcal F}(u_1,u_2) \, \is \, G_0 \; \biggl[\frac{\cos^2\left(\frac{\pi v}{2}\right)}{e^{-\ii\rr}\sin u_{13}\sin u_{23}+e^{\ii\rr}\cos(u_{13}-\frac{\pi v}{2})\cos(u_{23}+\frac{\pi v}{2})}\biggr]^{{2h}}\!\!\,.
 \label{eq:twisted-correlator-here}
\eea
Here $G_0$ fixes the free-fermion normalization, and we set $u_{ij}=u_i-u_j$. 
In Appendix \ref{app:twisted-syk-correlator} we give a geometric description of twisted correlators in terms of monodromy matrices that relate the jump across the twist to the de Sitter shockwave.

\subsection*{SYK OTOC}

\vspace{-1mm}
\def\hhh{h}

For a crossed SYK four-point function in energy space there are four vertex factors, denoted by $\Gamma_{ij}$ below, given in table \ref{table:one}. Recoupling the two crossing chords gives the $\sfq$-deformed SU(1,1) $6j$-symbol, and the total energy space OTOC reads \cite{Berkooz:2018jqr}
\bea
\mathcal{F}_{\rm SYK}(\tg{\boldsymbol{m}},\tpp{\boldsymbol{s}}) \is
\Gamma_{12}\Gamma_{34}\Gamma_{23}
\Gamma_{14}\; 
\biggl\{\begin{matrix}\spc \tg{m_1}\spc  &\spc \tg{m_2}\spc & \spc \tb{s_\vV}\spc\\
\spc \tg{m_4}\spc & \spc \tg{m_3}\spc &\spc \tred{s_\vW}\spc
\end{matrix}\biggr\}_{\! \sfq} .
\label{eq:syk-crossing} 
\eea
Here the prefactor is short-hand for the vertex and edge contributions that follow from the SYK rules listed in table \ref{table:one}.
In the boosted semi-classical $\lambda \to 0$ limit the OTOC amplitude factorizes into an SYK scramblon kernel and four wave functions \cite{Choi_2023, mukhametzhanov2023largepsykchord},
\bea
 & & \hspace{-11mm}  \mathcal{F}_{\rm SYK} (\boldsymbol{m},\tpp{\boldsymbol{s}}) =
 {\cal S} (Q)\spc \Psi_{\vV}(\omega_1)\Psi_\vV(\omega_3) \spc \Psi_{\vW}(\omega_2)\Psi_{\vW}(\omega_4)\, ,\large{}^{\strut}\ \\[3.5mm]
 {\cal S} (Q)  \is  \spc \kappa^{2\ii  Q} \,  {
 \Gamma\bigl(\ii Q\bigr)},  \qquad \quad
 \Psi_{j}(\omega_a)  = 
\textstyle  \Gamma\bigl(\frac 1 2 + \ii  \omega_a + \ii  s_j  \bigr)\ . \ \ 
\label{eq:syk-recoil}
\eea 
Here $ \kappa\equiv 
   \mbox{\large $\frac 8\lambda$}\cos\mbox{\large $\frac{\pi v}{2}$} $ fixes the overall scale of the boost, and we use the spectral parametrization \eqref{eq:energy-params} in terms of the scramblon energy $Q$ and energy differences $\omega_i$.
To write the OTOC in the time domain, let $G_\vV$ and $G_\vW$ denote the respective SYK two-point functions  for weights $s_\vV$ and $s_\vW$. The boosted SYK OTOC can then be cast in the form ($T = (t_1+t_3-t_2-t_4)/2$)\footnote{The $U$-function admits the integral representation
$
z^b U(b,1+b-d,z)
 =\frac1{\Gamma(b)}\int_0^\infty t^{b-1}e^{-t}(1+t/z)^{-d}\,\dd t. $} 
\bea
\label{eq:syk-otoc}
& & \qquad\quad \ {\mathcal{F}}_{\rm SYK}(T,\boldsymbol{t}) \,= \, {G_\vV \spc G_\vW} 
\; z^{1-2\ii s_\vV}U(1\!-\!2 \ii s_\vV,a,z),\\[3mm] 
& &  z\,\equiv  e^{-T} 
{\kappa\spc e^{\ii \pi v}\cosh\Bigl(\frac{t_{13}}{2}\Bigr)\cosh\Bigl(\frac{t_{24}}{2}\Bigr)},
\quad\quad  a=1\nspc +\nspc 2\ii (s_\vW\!-\nspc s_\vV)\,.\qquad 
\eea

\medskip

\section{Paired SYK model} \label{sec:paired-syk-model}

\vspace{-1mm}

We now turn to the dictionary between the de Sitter shockwave amplitude and the OTOC of a coupled DSSYK model. The coupled model is defined by taking two identical SYK models and imposing the equal energy constraint
\bea
\label{eq:equal-energy-two}
H_L = H_R\,.
\eea
This constraint is imposed at the microscopic level, before performing disorder averaging. The rules for computing correlators in this paired model are outlined in \cite{Narovlansky:2023lfz,Narovlansky:2025dynamics}.
The proposed SYK/3D de Sitter duality is motivated by the close link between the diagrammatic rules that specify the correlators on both sides. 
Low energy SYK correlators exhibit an SU(1,1) conformal symmetry that lifts to the double scaling limit: DSSYK correlators are uniquely characterized by a $\sfq$-deformed SU(1,1) symmetry \cite{Berkooz:2018jqr}. 
Similarly, 3D de Sitter correlators in the probe limit are uniquely characterized by their invariance under the de Sitter isometry group SL(2,$\mathbb{C}$) \cite{Kim:2026jvp}. 
At finite $G_N$, a particle transforming in the principal series representation $s$ creates a conical defect angle $\delta= 8\pi G_N s$ \cite{Deser:1983nh}. The SYK and de Sitter backreaction effects can both be incorporated by introducing a $\sfq$ deformation \cite{Verlinde:2026SYK}\footnote{Supporting evidence for  the $\sfq-$deformation of the gravitational algebra is reported in \cite{Verlinde:2026SYK} . See also \cite{Chandra:2026awz} for a related  --- albeit slightly different --- proposal.} 
\bea
 \sfq=e^{-\lambda},\qquad
 \lambda= 2p^2/ N = {4\pi G_N},\qquad 0<\sfq<1.
 \label{eq:q-deform}
\eea
 The $\sfq$-parameter associates a given representation labeled by $s$ to an SL(2,$\mathbb{C}$)  conjugacy class labeled by $\delta/2=\lambda s$.

\subsection{Paired SYK TOCs}
\vspace{-1mm}

The table below lists the combinatorial rules that govern the correlators in DSSYK and in dS$_3$ gravity as dictated by their respective $\sfq-$deformed symmetries \cite{Verlinde:2026SYK}
\smallskip

\begin{table}[hbtp]
    \centering
\begin{tabular}{|p{2.8cm}|p{5.3cm}|p{5.3cm}|}
\hline
{$\begin{tikzpicture}[baseline=-.6ex,scale=.9]
  \draw[thin] (-1.6,.88)--(1.6,-.75); 
  \draw[thin,white] (1,-.7)--(2,-.7);
  \node[black] at (-.55,-.4) {component\ ${}$};
  \node[black] at (.5,.4) {\ \ theory\qquad};
 \end{tikzpicture}$~~${}$}  & \qquad\ \ \  SYK \ $\simeq$ \; SU(1,1)$_\sfq$ \Large ${}^{\strut}_{\strut}$ & \quad\ dS$_3$ gravity $\simeq$ \;SL(2,$\mathbb{C})_{\sfq}$\\
\hline 
\hline 
$\raisebox{-2mm}{\quad \begin{tikzpicture}[baseline=-.6ex,scale=.66,font=\small]
  \draw[thick] (-1.3,0) arc[start angle=150,end angle=30,radius=1.5];
  \fill (-1.3,0) circle(2pt); \fill (1.3,0) circle(2pt);
  \node[below] at (0,.65) {$s$};
 \end{tikzpicture}}$  & \quad\ \ \raisebox{0mm}{\quad$\rho_\sfq(s) = $ \Large $\frac{1}{\Gamma_\sfq(1\, \pm \, 2\ii s )}\Large {}^{\strut}_{\strut}$} & \quad \ \ \raisebox{0mm}{\quad $\rho(s) = $ \Large $\frac{1}{\Gamma_\sfq(1\, \pm \, 2\ii s )}$}
 \\
 \hline
 \raisebox{0mm}{\quad $
 \begin{tikzpicture}[baseline=-.6ex,scale=.9,font=\small]
  \draw[thick] (0,-.9)--(0,.9);
  \draw[thick,red!55!black] (-1.15,0)--(0,0);
  \fill (0,0) circle(2pt);
  \node[right] at (0,.75) {$1{}^{\strut}$};
  \node[right] at (0,-.75) {$2{}_{\strut}$};
  \node[above,red!55!black] at (-.8,0) {$s$};
 \end{tikzpicture}$}  &\ $V_{\sfq}(s) = $ \mbox{\small $\sqrt{\Gamma_{\sfq}\bigl(\frac{1}{2}\! - \!\ii  s \pm \ii s_1 \pm \ii s_2 \bigr)}$} &\ $V_{\mathbb{C}}(s) = $ \mbox{\small $\sqrt{\Gamma_{\sfq}\bigl(\frac{1}{2}\! \pm \!\ii s \pm \ii s_1 \pm \ii s_2  \bigr)}$} \\
\hline
\mbox{\ \ \begin{tikzpicture}[baseline=-.6ex,scale=.8,font=\small]
 \coordinate (A) at (45:1.35); \coordinate (B) at (135:1.35);
 \coordinate (C) at (225:1.35); \coordinate (D) at (315:1.35);
 \draw[thick,blue!85!black] (A)--(C);
 \draw[thick,red!55!black] (B)--(-.11,.11);
 \draw[thick,red!55!black] (.11,-.11)--(D);
 \node[above] at (0,.5) {$3$};
 \node[below] at (0.1,-.5) {$1$};
 \node[right] at (.6,0) {$2$};
 \node[left] at (-.6,0) {$4$};
 \node[right,blue!85!black] at (.9,.9) {$s'$};
 \node[left,red!55!black] at (-.9,.9) {$s$};
\end{tikzpicture}} &\quad\ \  $\bigl\{ 6j\bigr\}_{\sfq} = $   $\sixj{\,1}{\,2\,}{s'}{\,3}{\,4\,}{s\,}_{\sfq}$ & \quad\ \  $\bigl\{ 6j\bigr\}_{\mathbb{C}} = $  $\sixj{\,1}{\,2\,}{s'}{\,3}{\,4\,}{s\,}_{\mathbb{C}}$ \\ 
\hline
\end{tabular}
\caption{Table of the diagrammatic rules of double scaled SYK and of 3D de Sitter gravity.}
\label{table:one}
\end{table}

\noindent
The first two rows of the table indicate that we can view 3D de Sitter gravity as a system that consists of a pair of two  microscopically identical SYK models.\footnote{Given their respective symmetries, this is not a coincidence. The complexified $\mathrm{dS}_3$ isometry algebra decomposes into two commuting complexified SYK algebras, $
\mathfrak{so}(3,1)_{\mathbb C}
\;\simeq\;
\mathfrak{sl}(2,\mathbb C)_L\oplus\mathfrak{sl}(2,\mathbb C)_R.$ The de Sitter reality condition exchanges the two factors. This relationship generalizes to the $\sfq$-deformed algebras.}

In \cite{Narovlansky:2023lfz}, the pairing of the two copies of DSSYK is enforced via the equal-energy constraint $
H_L=H_R.$ Physical operators are constructed by taking the product of two operators of complementary weights $h$ and $1-h$ and integrating over their relative time. Applying this construction to time-ordered correlators leads to the schematic convolution formula 
\bea
\mathcal A_{\rm TOC}(\boldsymbol t)
=
\int \d^{\,n-1}\boldsymbol u\;
A_{L}(\boldsymbol t+\boldsymbol u)\,
A_{R}(\boldsymbol t-\boldsymbol u)\, .
\label{eq:toc-convolution}{\large {}_{\strut}}
\eea
Here $A_{L}(\boldsymbol{t_L})$ and $A_{R}(\boldsymbol{t_R})$ denote the time-ordered correlator of the SYK$_L$ model with operator weights $h_j$ and the SYK$_R$ model with shadow operator weights $1-h_j$. The physical time variable $\boldsymbol{t}= (\boldsymbol{t}_L + \boldsymbol{t}_R)$ labels the midpoint of the two SYK times.\footnote{Time-translation invariance makes the integrand invariant under $u_j\mapsto u_j+c$ for all $j$, so we have fixed one redundant integration by setting $u_n=0$. In particular, the two-point function involves a single convolution.}

In energy space, each relative-time integral equates the spectral labels in the two copies. Starting from intermediate states with $E_L=E_R$, we may assign a common energy label to each intermediate segment. Assuming the equal energy constraint is imposed at the microscopic level, each such energy label is summed once, with the single spectral measure in the first row of table \ref{table:one}. At each insertion, the two complementary weights $\tfrac12\pm is$ supply the two factors of the de Sitter vertex,
\bea
\mathbf{V}(s)=V_{\sf q}(s)\,V_{\sf q}(-s).
\eea
Gluing all vertex factors along the common energy segments reproduces the energy-space rules of observer-anchored amplitudes in $\mathrm{dS}_3$ gravity for every uncrossed diagram in \cite{Kim:2026jvp,Verlinde:2026SYK}. 

\medskip

\subsection{Paired SYK OTOC}
\label{sec:paired-otoc}

\vspace{-1mm}

We now turn to the OTOC between physical operators in the paired SYK model. 
\bea
    \label{eq:VW-OTOC2}
        {\mathcal F}_{\rm OTOC}(\mathbf{t}) & \equiv & {\rm Tr}{\Bigl({\mathbf{V}(t_4)} {\mathbf{W}(t_3)}
       {\mathbf{V}(t_2)}{\mathbf{W}(t_1)}\Bigr)} .
\eea 
This requires an essential new  ingredient, namely a prescription for pairing the two SYK crossing kernels (see table \ref{table:one}). 
As a first proposal, we could try to apply the convolution formula \eqref{eq:toc-convolution} for physical operators directly to the crossed SYK four-point function and compare the result with the gravitational shockwave amplitude. 
The formula \eqref{eq:toc-convolution} indeed works well for the time-ordered correlators and it is natural to try to extend its success to the OTOC regime. This approach is studied in energy space in \cite{Narovlansky:2025dynamics} and \cite{Verlinde:2026SYK}. 

Here we focus on the paired OTOC in the time domain. Moreover, we will use the HKLL-like formula \eqref{eq:physical-operator-HKLL} for the physical operators instead of \eqref{eq:syk-physical-operator}. Formally, the two definitions are equivalent and related via a shadow transform. However, the HKLL operators are built on the important assumption that the two SYK models can be paired such that their time coordinates can be treated as a pair of $(z,\bar{z})$ coordinates defined on a single complex plane. This property is not automatic but it is part of our pairing prescription.  We will comment in the concluding section on how this property may be realized in a microscopic construction. For the present discussion, we will adopt it as part of our pairing dictionary. 

The HKLL operator allows for a manifest action of the SL(2,$\mathbb{C}$) isometry group \cite{Goto:2026ipq}. As explained in Appendix \ref{app:twisted-syk-correlator},  this naturally lifts Streicher's geometric construction of a twisted SYK two-point function to a group theoretic description of a 3D gravitational scattering amplitude. In  this subsection, we  will explicitly verify this correspondence. 

Before we turn to the computation, let us first specify how the crossed four-point function of the physical HKLL operators \eqref{eq:physical-operator-HKLL} can be written as the convolution product of two single SYK four-point OTOCs. 
We start by specifying our coordinates. In total, we have four complex HKLL integration variables and four physical coordinates. One complex integration variable and one physical coordinate are redundant because of time translation symmetry. This leaves six real HKLL integrals and three physical time coordinates. For the physical coordinates, we will use $\boldsymbol t=(t_{13},t_{24})$ for the two within-pair separations and $T$ for the separation of their centers. We set
$\boldsymbol{t}_{L,R}=\boldsymbol{t}\pm\ii\boldsymbol \theta$, with $\boldsymbol\theta=(\theta_{13}, \theta_{24})$,
and $T_{L,R} = T\pm\ii \phi$. 

The total OTOC convolution integral then proceeds in two steps. First, we perform the convolution integrals over the imaginary time differences between each identical operator pair
\bea
\label{eq:pair-convolution-one}
{F}_{\rm pair}(T,\phi,\boldsymbol{t})  \is \int
\dd^2\boldsymbol{\theta}\;
F_L(T+\ii\phi,\boldsymbol{t}+\ii\boldsymbol\theta)
 F_R(T-\ii\phi,\boldsymbol{t}-\ii\boldsymbol\theta).
\eea
This integral enforces that the energy jumps across the operator pairs preserve the equal energy constraint \eqref{eq:equal-energy-two}. 
Here $F_L$ and $F_R$ denote the analytic continuation from the Euclidean domain of the individual SYK crossed four-point functions, with the analytic continuation prescribed by the original operator ordering.

The remaining four real HKLL integrals implement a simple leg pole transform. Defining $T_\sigma=\tfrac12(\sigma_1+\sigma_3-\sigma_2-\sigma_4)$ and $\mathbf t_\sigma=(\sigma_{13},\sigma_{24})$, we have
\bea
\label{eq:legpole-integral}
\mathcal{F}(T,\phi,\boldsymbol{t})
\is \int\prod_{j=1}^4
\big[d\sigma_j\,K_{h_j}\!(t_j\!-\nspc\sigma_j)\big]\,
F_{\rm pair}(T_\sigma,\phi,\boldsymbol{t}_\sigma),\\
& & 
K_h(t)\, =\, \frac{1}{(2\cos t)^{2(1-h)\!\!\!}}\;\,.\Large \strut
\eea
In the energy domain, the transform \eqref{eq:legpole-integral} amounts to multiplication by a leg-pole factor
\bea
\widehat K_h(\omega)
= 
\frac{
\Gamma(1-h\pm \ii\omega/2)
}{2\Gamma(2-2h)}.
\eea

We see that the paired SYK correlator $\mathcal{F}(T,\phi,\boldsymbol{t})$ depends on three time variables and one remaining angular variable $\phi$. 
We propose that on the gravity side, we can interpret $\phi$ as the impact angle of the horizon scattering process. This dictionary has several motivations. First, as discussed above, the de Sitter horizon and the SYK thermal circle share many geometric properties. Secondly, as outlined in Appendix \ref{app:twisted-syk-correlator}, the SL(2,$\mathbb{C}$) action on 3D de Sitter coordinates naturally combines the time coordinate on the static patch with the angular coordinate $\phi$. Since $T$ is the time difference between the $VV$ and $WW$ pairs, it is then natural to interpret $\phi$ as the angular separation between the corresponding bulk trajectories.
With this motivation, we propose to identify the paired SYK correlator $\mathcal{F}(T,\phi,\boldsymbol{t})$ with the de Sitter shockwave scattering amplitude at fixed impact angle $\phi$.\footnote{Alternatively, one can interpret $\phi$ as the angle between the recoil imparted by the $V$ and $W$ particles.} 

As a final step, we project the amplitude onto the s-wave amplitude by performing the integral over the Euclidean time separation $\phi$ between the two
\bea
\label{eq:pair-convolution-two}
{\mathcal F}(T,\boldsymbol{t}) \is 
\int_{-\alpha}^{\alpha} \dd \phi \; {\mathcal F}(T,\phi,\boldsymbol{t}) \,.
\eea
This step is a physical choice to focus on the $s$-wave amplitude. The important feature of this projection is that the $\phi$ domain is restricted to the physical interval $[-\alpha,\alpha]$. We will now explain why this restriction is naturally implemented in the paired SYK model and identify the value of the opening angle $2\alpha$.

\begin{figure}[t]
\centering
\begin{tikzpicture}[scale=1.72,>=Stealth,font=\footnotesize]
 \begin{scope}[xshift=-2.35cm]
  \draw[blue,line width=0.85pt] (0,0) circle (1.03);
  \coordinate (W1) at (0:1.05);
  \coordinate (W3) at (180:1.05);
  \coordinate (V2) at (115:1.05);
  \coordinate (V4) at (295:1.08);
  \draw[red,line width=1.0pt] (V4)--(V2);
  \draw[blue,line width=1pt
   ] (W1)--(W3);
  \draw[ink,->] (0:0.48) arc[start angle=0,end angle=115,radius=0.48];
  \node[fill=white,inner sep=1pt] at (53:0.3) {$\phi_L$};
  \foreach \a in {0,180} \fill[green] (\a:1.03) circle (1.2pt);
  \foreach \a in {115,295} \fill[red] (\a:1.03) circle (1.2pt);
  \node[green,right] at (W1) {\small $W$};
  \node[green,left] at (W3) {\small $W$};
  \node[red,left] at (V2) {\small $V$};
  \node[red,right] at (V4) {\small $V$};
 \end{scope}
 \begin{scope}[xshift=1.5cm]
  \coordinate (W1) at (25:1.05);
  \coordinate (W3) at (205:1.05);
  \coordinate (W1b) at (155:1.05);
  \coordinate (W3b) at (335:1.05);
  \coordinate (V2) at (135:1.05);
  \coordinate (V4) at (315:1.08);
  \node[red,left] at (V2) {\small $V$};
  \node[red,right] at (V4) {\small $V$};
  \draw[ink,->] (25:.4) arc[start angle=25,end angle=135,radius=0.4];
  \node[fill=white,inner sep=1pt] at (80:0.25) {$\phi_L$};
  \draw[red,line width=1.0pt] (V4)--(V2);  
  \draw[blue,opacity=.5,dashed,line width=1pt  ] (W1)--(W3);
  \draw[blue,opacity=.5,dashed,line width=1pt  ] (W1b)--(W3b);
  \foreach \a in {135,315} \fill[red] (\a:1.03) circle (1.2pt);
  \draw[blue,line width=1pt] (25:1.03)
    arc[start angle=25,end angle=155,radius=1.03];
  \draw[blue,line width=1pt] (205:1.03)
    arc[start angle=205,end angle=335,radius=1.03];
  \draw[gold,line width=1pt] (335:1.03)
    arc[start angle=335,end angle=385,radius=1.03];
  \fill[blue,opacity=.7] (25:1.03) circle (1.2pt);
  \fill[blue,opacity=.7] (335:1.03) circle (1.2pt);
  \draw[gold,line width=1pt] (155:1.03)
    arc[start angle=155,end angle=205,radius=1.03];
  \fill[blue,opacity=.7] (205:1.03) circle (1.2pt);
  \fill[blue,opacity=.7] (155:1.03) circle (1.2pt);
  \node[blue,align=center] at (0,-.75) {\scriptsize physical\\[-1mm] $\pi v$};
  \node[blue,align=center] at (0,.75) {\scriptsize $\pi v$\\[-1mm] physical};
  \node[gold,align=left,anchor=west] at (1.01,0) {\footnotesize\ \ fake\\ $\pi(1-v)$};
  \node[gold,align=left,anchor=east] at (-1.01,0) {\footnotesize \ \ fake\\$\pi(1-v)$};
 \end{scope}
\end{tikzpicture}
\caption{Rotating the $V$ pair along the thermal circle changes its angle relative to the $W$ chord (left). On the extended circle, the range of $\phi_L$ is restricted to $2\pi v < 2\pi$ (right).}
\label{fig:circles}
\vspace{-2mm}
\end{figure}
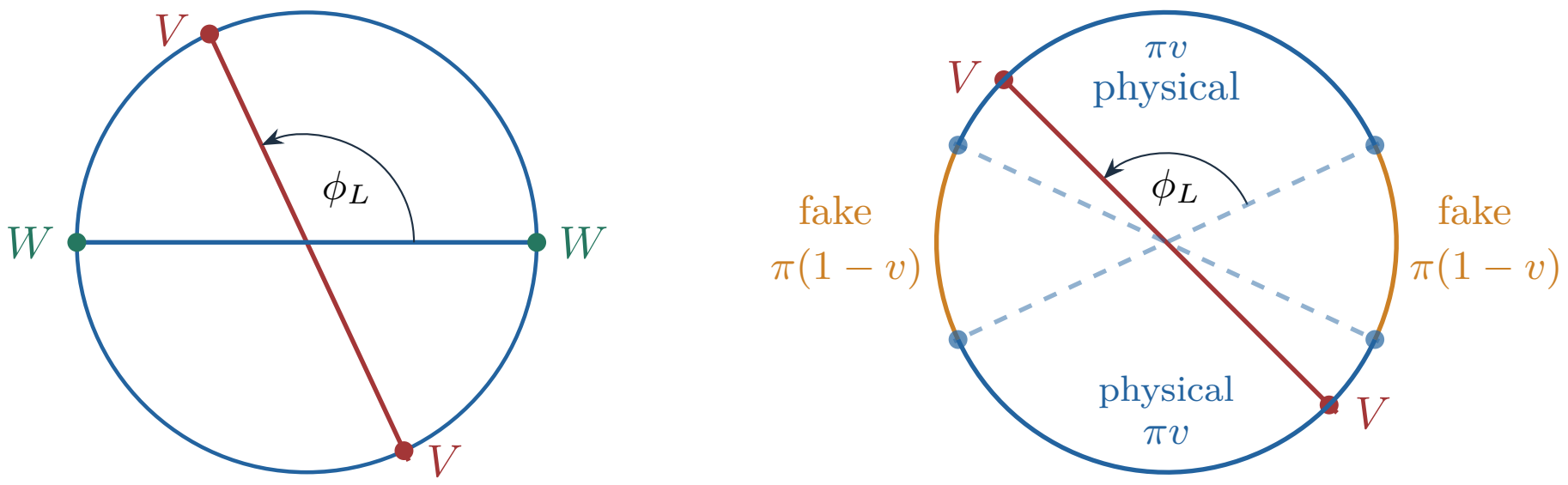

As seen from \eqref{eq:pair-convolution-one}, $\phi$ parametrizes the difference $\phi = (\phi_L -\phi_R)/2$ of imaginary time separations between the $VV$ and $WW$ pairs of  SYK$_L$ and SYK$_R$. 
The allowed physical range of the angular separation $\phi$ follows from the thermal ordering for, say, the SYK$_L$ model shown in figure~\ref{fig:circles}. 
As shown on the left, $\phi_L$ measures the separation along the thermal circle of $VV$ relative to $WW$. The right panel indicates that the accessible range of $\phi_L$ is limited to lie within the physical segment of the full $2\pi$ thermal circle. Consequently, the difference angle $\phi$ is also restricted to the same range.\footnote{We can also consider an alternative holographic dictionary in which the angular range of the Schwarzschild-de Sitter geometry is given by the complement $2\pi(1-v)$ of the physical SYK thermal circle. We will discuss this alternative dictionary in the concluding section. }
This is the fake circle phenomenon. For the OTOC, it is responsible for the phenomenon of sub-maximal chaos: a natural  $2\pi$-periodicity that would follow from the Lyapunov exponential $e^T$ exceeds the KMS periodicity $\beta<2\pi$.  Via our dictionary and the identification of $\phi$ with the impact angle, the KMS restriction translates into the reduced opening angle $2\alpha= 2\pi(1-4 G_N M)$ of the Schwarzschild-de Sitter spacetime.

\medskip

\subsection{Paired twisted correlator}
\vspace{-1mm}

A common approach to studying gravitational scattering is to consider the propagator of a light probe particle in the shockwave geometry created by a boosted heavy particle \cite{tHooft:1987vrq}.
In Appendix \ref{app:twisted-syk-correlator}, we give a group theoretic description of the de Sitter shockwave scattering based on this approach. The dual problem on the SYK side is to consider the
two point function of the HKLL-type physical operators \eqref{eq:physical-operator-HKLL} in a non trivial background given by the heavy Streicher twist \eqref{eq:twisted-correlator-here}:\footnote{Here we used planar coordinates, appropriately shifted on the fake circle:
\begin{equation}
    z_1=\ii\,e^{2\ii (u_1-\pi v/2)}, \qquad z_2=\ii e^{2\ii u_2}\,.
\end{equation}Below, we introduce the angles $\phi_i=\pi/2- {\rm arg}(z_i)$.} \footnote{Here we used the antipodal bulk to boundary propagator (cf. \eqref{eq:bulk-to-boundary-one}). As explained in \cite{Kim:2026jvp}, this choice avoids divergences in the integral and is consistent with the position of the holographic screen.}
\bea\label{eq:twisted-physical-correlator}
    \bigl\langle\mathbf{V}(t_1)\mathbf{V}(t_2)\bigr\rangle_r\is\int \prod_{i=1,2}\d^{2}z_i\,K_h(t_i, z_i)\,\braket{V_h^L(z_1)V_h^L(z_2)}_r\,\braket{V_h^R(\bar z_1)V_h^R(\bar z_2)}_r\, ,\quad \\[1mm]
& & \qquad K_h(t;z)=\biggl(\frac{e^{t}}{e^{2t}+z \bar{z}}\biggr)^{2(1-h)}.
\label{eq:HKLL-kernel}
\eea
The subscript $r$ indicates the twist due to the heavy bilocal operator 
\bea
\bigl\langle V(z_1)V(z_2)\bigr\rangle_r 
\, \equiv\,  \bigl\langle V(z_1)V(z_2)\, e^{\frac{2\ii \rr}{\lambda}\hat\sigma(z_3, z_4)}\bigr\rangle
.
\eea
Here $2r = \lambda s_\vW$.
As explained in the previous section and in Appendix \ref{app:twisted-syk-correlator}, the twist represents the effect of the heavy $WW$ operator pair; this insertion
creates a jump condition on the twisted two-point function which can be viewed as the dual representation of the de Sitter shockwave jump. We wish to make this interpretation explicit.\footnote{See Appendix \ref{app:twisted-syk-correlator} for a more detailed discussion of the classical correspondence between the de Sitter shockwave and the SYK twisted two-point function.}

We study the boosted shockwave limit 
with $z_{3,4}=\pm \ii e^{T}$, sending
$T\to\infty$,  $r\to0$ while  keeping $re^{T}$ fixed.
In this limit
\bea
\;\; \bigl\langle V(z_1)V(z_2)
    \bigr\rangle_r\; & \to & \; 
    \left[\frac{1}{z_1+z_2- y}\right]^{2h_V}\!\!\!, \qquad   
\quad\ y =  \frac{\rr e^T}{\mathsf{c}\,} \,\qquad \mathsf{c}\equiv \cos\frac{\pi v}2\, .
\eea
Pairing with the antiholomorphic sector, with our prescription that the time variables of both models are complex conjugates, gives
\bea
\bigl\langle V_L(z_1) V_L(z_2) \bigr\rangle_r \bigl\langle V_R(\bar{z}_1)  V_R(\bar{z}_2)
    \bigr\rangle_{\bar r}
\, =\, \biggl|\frac{1}{z_1+z_2-y}\biggr|{\Large \strut}^{4h_V}.
\eea

Performing the convolution integral with the two HKLL kernels over the imaginary part of $u_i$ via complex beta integrals \cite{Neretin_2023} yields the following expression (here $\omega_{1,3}=Q\pm\nu$)
\begin{equation}
\begin{split}
    &\bigl\langle\mathbf{V}(t)\mathbf{V}(-t)\bigr\rangle_r=\int\d\phi_1\,\d\phi_2\int\d Q\,\d \nu \, e^{2iQT
    } e^{2\ii \nu t}\left(\frac{ \rr}{\mathsf{c}}\right)^{\! 2\ii Q}\\[2.5mm] &\quad\times\; \, 
    \sum_{n, m\in\mathbb{Z}}e^{\ii n\phi_1 +\ii m \phi_2}\; (-\ii)^{n+m}\,\Psi_{n}(\omega_1)\spc \Psi_{m}(\omega_3)\; \frac{\Gamma\left(\frac{n+m}{2}-\ii Q\right)}{\Gamma\left(1+\frac{n+m}{2}+ \ii Q\right)}\,.
    \label{eq:twisted-partial-wave}
\end{split}
\end{equation}
Recalling that $\phi_i= \pi/2- {\rm arg}(z_i)$ is a coordinate on (half of) the fake circle, the physical integral is  restricted to $|\phi_i|\leq \pi v/2$. For a principal series weight $h_\vV=1/2+\ii s_\vV$, the wavefunction $\Psi_n$ coincides with the gravitational wavefunction \eqref{eq:wavefunctionv} times an $n$-dependent phase 
\begin{equation}
\label{eq:phinm}
\Psi_n(\omega) \, =\,  e^{\ii\Phi_{n}-\ii\Phi_0}\spc  \Psi_\vV(\omega),\ \ \  \qquad e^{\ii \Phi_n}  =
\frac{\Gamma\left(\frac{1}{2}- \frac{\ii \omega}{2}+\frac{n}{2}-\ii s_{\vV}\right)}
     {\Gamma\left(\frac{1}{2}+\frac{ \ii\omega}{2}+\frac{n}{2}+\ii s_{\vV}\right)}\, .
\end{equation}

A few comments are in order. In the above equation, $n$ and $m$ label $\text{SL}(2,\mathbb{C})$ angular momenta for the probe particle \cite{Derkachev:2019bcl, Kim:2026jvp}. Following the discussion of section \ref{subsec:horizon-otoc}, we interpret this as the particle's angular momentum measured at the horizon. 
 To compare with the observer centric gravity result for the wavefunction \eqref{eq:wavefunctionv}, we should remove the external $n$-dependent leg phases as described above and in Appendix \ref{app:dS-partial-waves}.\footnote{As outlined in section \ref{subsec:horizon-otoc} and Appendix \ref{app:dS-partial-waves}, we can move the screen by promoting both the particle's angular momentum $\ell_i$ and impact angle $\phi_i$ to operators $\hat\phi_i$, $\hat \ell_{i}$ with non trivial commutators  $[\hat{\phi},\hat\ell_\vV] = \ii$.
The operation of transporting the operator from the horizon to the pode then amounts to commuting $e^{\ii\hat \Phi_{n,m}}$ to the other side of the $e^{\ii n \phi_1 + \ii m\phi_2}$ exponential. The phase then cancels against
 $e^{-\ii\hat\Phi_{0,0}}$, leaving the asymptotic wavefunction $\Psi_\vV$ measured at the pode.} 
The
scattering kernel then depends on the two angular momenta only through
their sum $N=n+m$. Summing over the relative angular momentum $(n-m)$ gives a Dirac comb, whose only support\footnote{The $\phi$ integrals are restricted to the fundamental domain for the twisted correlator defined in \cite{Streicher:2019wek}.} is at $\phi_1=\phi_2$. On the gravity side,
this delta function expresses the angular locality of the eikonal
interaction on the horizon: the incoming and outgoing particles
cross the shockwave at the same angular position
$\phi=\phi_1=\phi_2$, which we identify with the impact angle.

The above procedure is an element of the observer-centric HKLL reconstruction: our original HKLL operators \eqref{eq:physical-operator-HKLL} are identified with s-waves on the horizon, and moving their location to the observer worldline amounts to including (or removing) the corresponding propagation phase. Following the notation in Appendix \ref{app:dS-partial-waves} we denote the observer centric HKLL operators by $\widetilde{\mathbf{V}}(t)$.
We obtain:
\bea
    & & \quad \bigl\langle\widetilde{\mathbf{V}}(t)\widetilde{\mathbf{V}}(-t)\bigr\rangle_r = \int\! \d\phi\; {\cal F}(T,\phi,t),\\[3mm]
 {\cal F}(T,\phi,t)
 \is \int\! {dQ} \,
 \biggl(\frac{r\spc e^T}{\mathsf c} \biggr)^{2\ii Q}
 {\cal V}_{\spc 2\ii Q}(t)\,
 \sum_{n\in{\mathbb Z}}(- \spc \ii)^n e^{\ii n\phi}
 \frac{\Gamma(\frac n2-\ii Q)}
      {\Gamma(1+\frac n2+\ii Q)} .
\eea
Here we introduced the $t$-dependent spectral moments of the $V$ particle\footnote{We can also express the momentum moments as  $
 {\cal V}_k(t) \, =\, \int\limits_0^\infty \d p\,p^{1+k}
 K_{2is_V}(p\smpc e^t)K_{2is_V}(pe^{-t}).$}
\begin{equation}
\begin{aligned}
\label{eq:vspectral}
 {\cal V}_k(t)
 &=\int\!d\nu\,e^{2\ii\nu t}
 \Psi_\vV\bigl(\tfrac{\ii k}{2}+\nu\bigr)
 \Psi_\vV\bigl(\tfrac{\ii k}{2}-\nu\bigr)\,.
\end{aligned}
\end{equation}
with $\Psi_\vV(\omega)=\Gamma(\frac12-\frac{\ii\omega}{2}\pm is_\vV)$ the one-particle wave function. We see that our final expression for the twisted physical correlator exactly matches the gravitational shockwave amplitude with given impact angle $\phi$ given in equation \eqref{eq:partialwave-integral}.

To complete the calculation and obtain the full $s$-wave scattering amplitude, we need two more ingredients: the integral over the impact angle $\phi$ and the two-particle wave function of the $WW$ operator pair. We start with the latter.

\medskip

\subsection*{Including the $W$ wave function}
\vspace{-1mm}

So far we have treated the source of the twist as a classical background with a prescribed translation parameter $y$. Due to the fact that we have taken the boosted limit, we have lost the information of the wave function dependence of the correlator on the location of the $W$ insertions. On physical grounds, we should  restore the symmetry between $V$ and $W$ of our final answer. Following 't Hooft's shockwave methodology \cite{tHooft:1987vrq}, and noting that the heavy insertion has dimension $2r/\lambda$, we can achieve this by identifying the Streicher jump strength $r=\lambda p_\vW/4$ and averaging
over the momentum of the particle sourcing the jump. This 
amounts to the replacement
\begin{equation}
 \biggl(\smpc \frac r {\mathsf c} \smpc \biggr)^{\! 2\ii Q} \rightarrow\,
\bigl(M_{\rm eff}\bigr)^{\! -2\ii Q}\, {\cal W}_{2\ii Q}(t_\vW),\qquad M_{\rm eff} = \frac{2\mathsf{c}}{\lambda} =\frac{2\cos{\frac{\pi v}2}}{\lambda}{\Large{}_{\strut}}
\label{eq:meff}
\end{equation}
where ${\cal W}_k$ is defined analogously to ${\cal V}_k$ in \eqref{eq:vspectral}. Comparing the above equations with the gravitational results \eqref{eq:shock-profile-intro}, it is natural to identify (see equation \eqref{eq:effective-mass-match} below)\footnote{As an additional
 consistency check, we note that at zero relative frequency $\omega_\vW=0$ and large
$s_\vW$, one has $\Psi_\vW(-Q) \simeq s_\vW^{\ii Q}$. This factor can be absorbed into $r$. Hence in this regime, we reproduce the classical shockwave with $r \spc \equiv\spc  \lambda \spc s_\vW =\spc  4\pi G_Ns_\vW.$}
\begin{equation}
    \lambda=4\pi G_N\,.
\end{equation}
With this identification, the DSSYK result reproduces the $G_N$ expansion of the shockwave amplitude in $\rm{dS}_3$. We will write this expansion below.
\medskip

\subsection*{Scramblon expansion}
\vspace{-1mm}

We have shown that by applying the HKLL transform to Streicher's boosted two-point function, we obtain the scattering amplitude of a light particle $V$ in the presence
of a classical shockwave of strength $r$. 
We will now exhibit the $G_N$ dependence of the fixed-impact-angle scattering amplitude ${\cal F}_\pm(T,\phi,t)$ by writing it as a scramblon expansion.

The perturbative gravity expansion of the scattering amplitude is obtained by closing the $Q$
contour in the lower half-plane. At the $k$-th pole,
$2\ii Q=k$, only the angular momentum modes $n=k-2j$ with
$j=0,\ldots,k$ contribute. Performing the sum gives
\begin{equation}
 \sum_{j=0}^k\, \frac{e^{\ii(k-2j)\phi}}{j!(k-j)!}
 \, =\, \frac{(2\cos\phi)^k}{k!}.
\end{equation}
We thus arrive at the scramblon expansion at fixed impact angle \cite{Chen:2026boh}
\bea
 {\cal F}_\pm(T,\phi,t_\vV,t_\vW)
 \; \sim\; \sum_{k=0}^\infty\, \frac{1}{k!}\,
 \biggl(\frac{4\pi G_N}{\mathsf c}\,e^T\cos\phi\biggr)^k
 {\cal V}_k(t_\vV)\,{\cal W}_k(t_\vW) 
\eea
Each scramblon exchange contributes a factor proportional to
$G_N e^T\cos\phi$, while the two vertices are given by the corresponding
momentum moments of the external particles.

\subsection*{Integral over the impact angle}
\vspace{-1mm}

This concludes our discussion of the crossed amplitude of physical SYK operators at fixed impact angle. As discussed below figure \ref{fig:circles}, on the SYK side, the impact angle is defined as half the difference $\phi = (\phi_L - \phi_R)/2$ of the $L$ and $R$ Euclidean time separations between the $WW$ and $VV$ operator pairs. As explained in section \ref{sec:syk-tocs-otocs} and depicted in figure \ref{fig:circles},
this angular separation $\phi$ is restricted to lie on the physical part $|\phi|\leq\pi v/2$ of the $2\pi$ thermal circle. 
This restriction captures the conical defect created by the gravitational backreaction of a massive worldline in $\rm{dS}_3$, as shown in figure \ref{fig:ds-circle}. 

It is worth to note, however, that most of our formulas are symmetric under the replacement of $v \to 1-v$. Indeed, there are indications that the connection with de Sitter holography may involve the complement of the physical thermal circle, given by the fake segment of the extended $2\pi$ thermal  circle \cite{Narovlansky:2023lfz,susskind2022sitterspacedoublescaledsyk,Harlow:2026pwe}. 
Taking these hints seriously, we are led to identify the opening angle of the Schwarzschild-de Sitter geometry with the fake part of the $2\pi$ thermal circle. The 3D de Sitter physics should then be reconstructed from observables restricted to the interval $|\phi|\leq\pi(1-v)/2$.

So we have identified two possible identifications of the opening angle 
\bea
\label{eq:alphaid}
2\alpha =
\left\{ \begin{array}{cc} {\pi v} \ &\ {\mbox{(physical)}}\\[2mm] {\pi(1-v)} &\  {\mbox{(fake)}}\end{array} \right.
\eea
With either dictionary, our final $s$-wave amplitude derived from our HKLL operators takes the form \eqref{eq:pair-convolution-two}, matching the result obtained from de Sitter gravity in \cite{Chen:2026boh}. The SYK parameter $v$ runs over the range $v \in [-1,1]$. This points to the latter option as the more promising dictionary.   We will now present two arguments that support this identification. For recent discussion of related ideas, see \cite{Harlow:2026pwe,Lykken:2026lef}.

A first argument in favor of the fake circle dictionary is that the SYK calculation then exactly matches the gravitational result \eqref{eq:shock-profile-intro} for the effective mass 
\bea
M_{\rm eff} = \frac{2\cos\bigl(\tfrac {\pi v}{2}\bigr)}{\lambda}  = \frac{\sin(\alpha)}{2\pi G_N}.
\label{eq:effective-mass-match}
\eea

A second argument in favor of the second identification in equation \eqref{eq:alphaid} is that it maps the allowed range $v \in [-1,1]$ to the full parameter range $\alpha \in [0,2\pi]$ of the opening angle of the 3D Schwarzschild-de Sitter geometry. As shown below, the double scaled SYK spectrum has a maximum at the infinite temperature point $v=0$. 
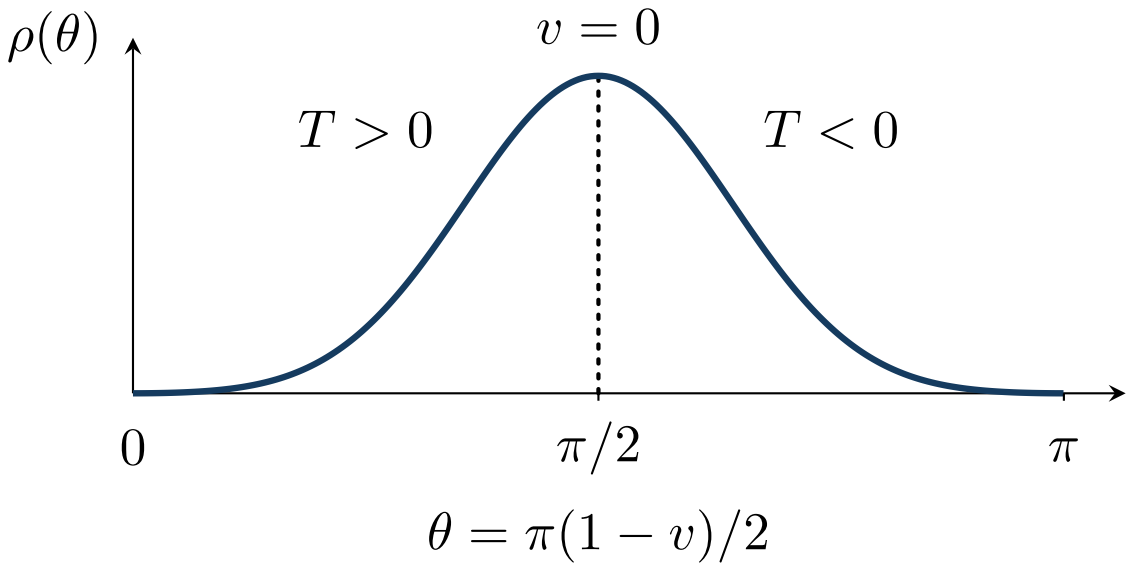
\[
\begin{tikzpicture}[x=2.8cm,y=3cm,scale=.7,>=stealth,
    declare function={g(\z)=exp(-2*\z*\z);}, font = \small]
  \draw[->] (0,0) -- (3.35,0);
  \draw[->] (0,0) -- (0,1.12) node[left=2pt] {$\rho(\theta)$};
  \draw[dotted,thick,line cap=round] (pi/2,0) -- (pi/2,1) node[above=2pt] {$v=0$};
  \draw[blue!60!black,very thick,smooth,samples=121,domain=0:pi]
    plot (\x,{sin(deg(\x))*(g(\x-pi/2)-g(\x+pi/2)-g(\x-3*pi/2))});

  \node at (pi/4,0.83)   {$T>0$};
  \node at (3*pi/4,0.83) {$T<0$};
  \node[below=2pt,text height=1.6ex] at (0,0) {$0$};
  \draw (pi/2,0) -- ++(0,-2pt) node[below,text height=1.6ex] {$\pi/2$};
  \draw (pi,0)   -- ++(0,-2pt) node[below,text height=1.6ex] {$\pi$};
  \node[below=18pt] at (pi/2,0) {$\theta=\pi(1-v)/2$};
\end{tikzpicture}
\vspace{-3mm}
\] 
The second relation 
in \eqref{eq:alphaid} identifies the range $2\alpha\in [0,\pi]$ with the positive temperature slope of the SYK spectrum (left), and  $2\alpha\in[\pi,2\pi]$ with the negative temperature slope of the SYK spectrum (right). As noted in \cite{Chen:2026boh}, the transition angle $2\alpha =\pi$ is precisely when (approaching from a smaller opening angle) the de Sitter shockwave profile $h(\phi) = -\cos(|\phi| - \alpha)$ can first change sign over the available range $|\phi|<\alpha$ and enter the anti-scrambling regime with a time advance instead of a time delay. This suggests that the apparent anti-scrambling behavior of the gravity dual may reflect the fact that the microscopic entropy has transitioned into a regime with negative temperature. 

\smallskip

\section{Concluding remarks}\label{sec:conclusion}
\vspace{-1mm}

We have presented some first steps towards the construction of a microscopic dual of shockwave scattering in 3D de Sitter spacetime, extending previous work linking dS$_3$ gravity and the double scaled SYK model. Our holographic map relies on HKLL bulk reconstruction in combination with Streicher's geometric description of out-of-time ordered SYK correlators in terms of a twisted two-point function. We have shown that this holographic dictionary reproduces scattering amplitudes of static patch observables projected on the horizon $s$-wave. This result aligns with recent investigations \cite{Kim:2026jvp} of observer anchored de Sitter correlators that indicate that the unitarity bounds can be satisfied by placing the holographic screen at an imaginary time distance $\Delta t = \ii \pi/2$ away from the observer worldline.   To obtain correlation functions as seen by a bulk observer at the center of the static patch involves a second reconstruction step, that peels off an angular momentum dependent observer-to-horizon-propagation phase from the bulk vertex operators.

The de Sitter horizon and the impact angle of the shockwave scattering process are identified with, respectively, the thermal circle and the Euclidean time separation between the pairs of operators along the thermal circle. On the gravity side, the range of physically allowed values of the impact angle $\pphi$ is bounded by the opening angle $2\alpha$ of the Schwarzschild-de Sitter geometry. We argued that this restricted angular range arises naturally via the fake temperature phenomenon of the SYK model.

We found that the correspondence requires that the two SYK models form a complex conjugate pair and that their time coordinates can be combined into a complex coordinate on a complex plane. We leave the question of how to achieve such a pairing between two SYK models to future work. Here we only make two brief comments:
\begin{enumerate}[leftmargin=*]
\vspace{-1.5mm}
\item{One natural place to look would be 2D SYK models of the type studied in \cite{Turiaci:2017zwd}. The kinetic term of the 2D model in \cite{Turiaci:2017zwd} is given by an integral over the 2D complex plane and factorizes into the wedge product of two chiral 1D kinetic terms. It would be interesting to investigate whether there exists a double scaled version of this 2D model with the required properties for our construction in this paper.}\vspace{-2mm}
\item{Recent studies of 3D de Sitter gravity amplitudes show that they factorize into a product of an SYK amplitude derived from the usual bilocal action \eqref{eq:liouaction} times an amplitude derived from a conjugate SYK model with the same bilocal action but with an opposite sign \cite{Blommaert:ObserverQuantization,Verlinde:2026SYK}. At the level of the chord rules, the first model has the usual chord intersection factor $\sfq = e^{-\lambda} < 1$ while the conjugate model has formal chord rules that involve an inverted intersection factor $\tilde{\sfq}= \sfq^{-1} = e^{\lambda}>1$. Formally, the paired model should then admit a $\sfq$-deformed symmetry that for $\sfq\to 1$  reduces to the SL(2,$\mathbb{C}$) isometry group.  It is tempting to speculate that the dualized SYK model may be responsible for the apparent anti-scrambling behavior.}
\end{enumerate}

Finally, we should note that the de Sitter shockwave scattering amplitude considered here describes the collision of signals propagating between the North and South pole of a 3D de Sitter spacetime. For a pair of observers, performing such a Gedanken experiment should be straightforward -- though measuring the scattering amplitude would still be a challenge. It is not evident, however, that the same amplitude describes a realizable experiment for a single de Sitter observer. Indeed, our construction of the bulk OTOC involves new subtleties relative to the dictionary between time-ordered SYK  and de Sitter amplitudes. These extra considerations likely reflect the difficulty of designing a realizable experiment that would measure the shockwave scattering phase in de Sitter gravity.

\vspace{-2mm}

\section*{Acknowledgements}

\vspace{-2mm}

We thank Andreas Blommaert, Jeevan Chandra, Daniel Harlow, Dongyeob Kim, David Kolchmeyer, Henry Lin, Vladimir Narovlansky, Boris Post, Xiaoliang Qi, Douglas Stanford, Damiano Tietto, Zhenbin Yang, Jiuci Xu and Ying Zhao for helpful discussions and comments.
This research is supported by NSF grant 2609862.

\medskip

\appendix

\section{De Sitter shockwave as a twisted SYK correlator}\label{app:twisted-syk-correlator}

\vspace{-1mm}

In this Appendix we give a geometric description of the de Sitter shockwave that allows for a direct comparison with the twisted correlator in DSSYK. In essence, each copy of the paired SYK model lives on a 2D twistor space. The jump condition of the twisted correlator of the two SYK models combines them via the pairing into the boosted shockwave geometry in 3D de Sitter space.

\medskip

\subsection*{Spinor decomposition of the de Sitter shockwave}

Three-dimensional de Sitter spacetime, with radius set to one, can be
described as the space of Hermitian $2\times 2$ matrices
\bea
X=
\begin{pmatrix}
X_0-X_1&X_2+\ii X_3\\
X_2-\ii X_3&X_0+X_1
\end{pmatrix}
=
\frac1{1-uv}
\begin{pmatrix}
2v&(1+uv)e^{\ii\phi}\\
(1+uv)e^{-\ii\phi}&2u
\end{pmatrix},
\eea
with $\det X=-1$ and invariant metric
\bea
ds^2=-\frac{4\,\dd u\,\dd v}{(1-uv)^2}
+\left(\frac{1+uv}{1-uv}\right)^2\dd\phi^2.
\eea
Here we used Kruskal coordinates with two static patch observers placed at the north and south pole worldlines at $uv=-1$ and the horizon at $uv=0$. A general position $X$ at the horizon $u=0$ is represented by a matrix of the form
\bea
X=\begin{pmatrix}
2v&e^{\ii\phi}\\e^{-\ii\phi}&0
\end{pmatrix}
\eea
The de Sitter spacetime isometries act on the $2\times 2$ matrix coordinates via
\bea
X\longmapsto GXG^\dagger,\qquad G\in {\rm SL}(2,\mathbb C).
\label{eq:embedding}
\eea
Localized matter sources can produce defects in the de Sitter spacetime, which can be characterized by means of holonomies.
A standard example is the Schwarzschild-de Sitter geometry with a heavy observer mass placed at the north and south poles. The observer mass causes a conical defect that restricts the angular coordinate to a range $ |\phi|<\alpha$ with $\alpha\leq\pi$. The conical defect 
is represented by a holonomy matrix
\bea
g_\gamma=\biggl(\begin{array}{cc}e^{\ii\gamma}&0\\0&e^{-\ii\gamma}\end{array}\biggr), \qquad \gamma = 2\pi - 2\alpha.
\eea

The shockwave geometry caused by the boosted matter particle located at $u= \phi = 0$ causing a stress energy source $
T_{uu}=P\,\delta(u)\delta(\phi)$
is also represented by a holonomy matrix $M$. The shockwave matrix $M$ can be decomposed into a product $M= Q_+ Q^{-1}_-$ of two parabolic holonomy matrices $Q_+$ and $Q_-$, each representing the shockwave jump on the two angular sides $\phi>0$ and $\phi<0$ of the particle trajectory.  The two shock gluing maps $Q$ are both null rotations of the form
\bea
Q =\biggl(\begin{array}{cc} 1\, &\, y \\[-.3mm] 0\, &\, 1\end{array}\biggr),
\eea
The horizon displacement follows from the action of $Q$ 
\bea
QXQ^\dagger
=\begin{pmatrix}
2 v+2 F(\phi)&e^{\ii\phi}\\
e^{-\ii\phi}&0
\end{pmatrix} \qquad
F(\phi)=\rm{Re}\!\left(ye^{-\ii\phi}\right).
\eea
Here we recognize the cosine profile: the coordinate shift is the
projection of a fixed transverse vector $y$ onto the horizon's unit
circle. In particular, $F_y''+F_y=0$ away from a source.

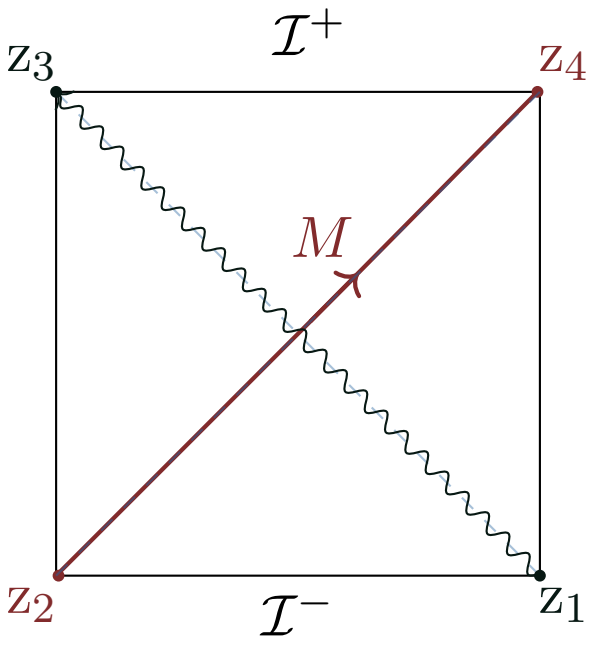
\begin{figure}[t]
\centering
\begin{tikzpicture}[scale=1.6]
\draw (2,-1) -- (4,-1) -- (4,1) -- (2,1) -- (2,-1);
\draw[\darkred,fill=\darkred] (2.01,-1) circle (.02);
\draw[\darkred,fill=\darkred] (3.99,1) circle (.02);
\path[draw=\darkred,thick,->] (2,-1) -- (3.25,.25);
\path[draw=\darkred,thick] (3.05,.05) -- (3.99,1);
\draw[thin,blue,dashed,opacity=.4] (2,1) -- (4,-1);
\draw[thin,blue,dashed,opacity=.5] (2,-1) -- (4,1);
\draw[\darkgreen,fill=\darkgreen] (4,-1) circle (.02);
\draw[\darkgreen,fill=\darkgreen] (2,1) circle (.02);
\draw[\darkgreen,decorate, decoration={snake, segment length=1.9mm, amplitude=.5mm},->] (4,-1) -- (2,1);
\draw[\darkred] (3.1,.4) node {$M$};
\draw[\darkred] (1.9,-1.12) node {$\ztwo$};
\draw[\darkred] (4.1,1.12) node {$\zfour$};
\draw[\darkgreen] (4.1,-1.12) node {$\zone$};
\draw[\darkgreen] (1.9,1.12) node {$\zthree$};
\draw (3.05,1.25) node { ${\cal I}^+$};
\draw (3,-1.15) node { ${\cal I}^-$};
\end{tikzpicture}
\caption{The boosted shockwave is represented by a holonomy matrix $M$.}
\end{figure}
To obtain a localized shock, we need to glue
across the horizon with the two different maps on the two angular sides of
the particle. The strength of the shock is determined by the Einstein equation $(\partial_\phi^2+1)F(\phi)= -4\pi G_NP\,\delta(\phi)$ with the given null stress energy source
\bea
F(\phi)=\frac{2\pi G_N P}{\sin\gamma} h_\gamma(\phi),\ & & 
h_\gamma(\phi)
=-\cos\bigl(|\phi|-\gamma\bigr).
\eea
The derivative jump at the particle is
$F'(0^+)-F'(0^-)=-4\pi G_NP$. The corresponding two parabolic maps and particle holonomy are explicitly
\bea
Q_\pm=\biggl(\begin{array}{cc}1&y_\pm\\0&1\end{array}\biggr),\qquad 
Q_+=g_\gamma Q_-g_\gamma^{-1},\qquad
y_\pm=-\frac{2\pi G_NP}{\sin\gamma}e^{\pm\ii\gamma}, 
\eea
where $+$ and $-$ refer to $\phi>0$ and $\phi<0$, respectively. The difference $y_+-y_-=-4\pi\ii G_NP$
fixes the localized source strength. With this orientation, the
particle holonomy is
\bea
M=Q_+Q_-^{-1}
=\biggl(\begin{array}{cc}1&-\ii 4\pi G_NP.\\0&1\end{array}\biggr).
\eea

The future and past boundary rays are matrices with determinant zero,
and can be written as a dyadic product of spinors,\footnote{See \cite{Mathys:2026pdq} for a recent discussion of spinors in the context of $\rm{AdS}_3/\rm{CFT}_2$.}
\bea
Z(\zz)= \zz\otimes\zz^\dagger
=\begin{pmatrix}
|z^1|^2&z^1\overline{z^2}\\
z^2\overline{z^1}&|z^2|^2
\end{pmatrix}.
\eea
The boundary matrices are defined up to rescaling. An elementary spinor
identity gives
\bea
|\zz_1\wedge M\zz_2|^2
\is 2Z_1\!\cdot\!\bigl(MZ_2M^\dagger\bigr).
\label{eq:invariant-separation-one}
\eea
The right-hand side is the invariant separation of a future and past boundary point transported through the jump $M$.
The kernel $|\zz_1\wedge M\zz_2|^{-2h}$ is a scalar boundary-to-boundary Green function associated with mass squared $m^2=h(2-h)$ twisted by the presence of the shockwave. In the main text, we push the boundary-to-boundary two-point function into the bulk via an HKLL-like prescription. The above spinor decomposition of the geodesic distance lies at the heart of the holographic dictionary between 3D de Sitter gravity and the paired SYK model. 

\medskip

\subsection*{Twisted SYK two-point function as a shockwave} 

\vspace{-1mm}

\def\hhh{h}

A twisted two point function can be conveniently written in terms of two component spinors and SU(1,1) matrices $M$ and $\widetilde{\!M}$ that implement the jump condition.
{Doubling the DSSYK model} and taking the product of two conjugate copies of twisted correlators supplies precisely the second spinor factor required by a real 3D de Sitter geometry.  This suggests that we can recast the holonomy matrices of the twisted correlator as a boosted de Sitter shockwave. Here we will make that intuition more concrete.


The geometric content of \eqref{eq:twopointfunction} becomes visible by expressing it as an antisymmetric spinor product. 
To write the thermal two-point function, we define ($\gamma=\pi(1-v)/2$)
\begin{equation}
 \zz(u)=\frac{1}{\sqrt{2\ii \sin\gamma}}
 \begin{pmatrix}e^{\ii (u-\pi/4)}\\e^{-\ii (u-\pi/4)}\end{pmatrix},
 \qquad \zz_1=\zz(u_1+ \gamma/2),\qquad \zz_2=\zz(u_2-\gamma/2).
 \label{eq:spinors}
\end{equation}
Given these definitions, the untwisted kernel is simply  
(here $z\wedge w \equiv z^1w^2-z^2w^1$)
\bea
\zz_1\wedge\zz_2 = 
\frac{ \sin(u_1-u_2+\gamma)}{\sin\gamma}
\eea
We can then write the twisted correlator \eqref{eq:twisted-correlator-here} in terms of an explicit jump matrix  $M$  as follows
\bea
 K=\zz_1\wedge M \zz_2, \qquad \quad M\is \cosh r\,\mathbb{1}+\frac{\sinh r}{\sin\gamma}
\begin{pmatrix}
\ii\cos\gamma&-e^{-2\ii u_3}\\
-e^{2\ii u_3}&-\ii\cos\gamma
\end{pmatrix}.
 \label{eq:jump-matrix}
\eea
One can easily check that this $M$ is an element of SU(1,1) 
\bea
M^\dagger\sigma_3 M=\sigma_3,\qquad \det M=1,
\qquad \sigma_3=\operatorname{diag}(1,-1), \qquad 
\tr M=2\cosh \rr,
\eea
and reduces to the identity matrix when the twist is removed.
The two fake disk identifications are generated by the diagonal SU(1,1) matrices $g_N$ and $g_S$
\bea
 g_N=g=\left(\small \begin{array}{cc} \!\! e^{\ii (\pi/2-\gamma)} \! & 0 \\[-.5mm] 0 &\!\! e^{-\ii (\pi/2-\gamma)}\!\! \end{array} \right),
 \qquad g_S=g^{-1}
 \eea
The dual holonomy $\widetilde{M}$ that describes the reflected Streicher jump  on the bra part of the thermal circle is given by
\bea
\widetilde M= \sigma_3 M^T \sigma_3 = \cosh r\,\mathbb{1}+ \frac{\sinh r}{\sin\gamma}
\begin{pmatrix}
-\ii\cos\gamma&-e^{\ii\gamma}\\
-e^{-\ii\gamma}&\ii\cos\gamma
\end{pmatrix}.
\eea
Combined, the four jump matrices satisfy the global holonomy constraint
 \bea
g_S M g_N \widetilde{M} =\mathbf 1.
 \label{eq:holonomy-closure}
\eea
Thus the product of the oriented jumps closes exactly. 

 The boosted OTOC arises by boosting a weak twist $r\to0$. A boost along the
observer axis is represented by $
B_T=\diag(e^{T/2},e^{-T/2})$.
Since $B_T$ commutes with the fake circle jumps $g_S$ and $g_N$, conjugating $M$ by $B_T$
preserves the holonomy constraint and leaves the observer identifications fixed.\footnote{Equivalently, we can continue the insertion of the twist $u_3\to iT$, and take the $T\to\infty$ limit.} The relevant
limit is
\bea
T\rightarrow \infty,\quad r\rightarrow0,\qquad
\lambda \smpc p_+ \equiv {r\smpc e^T} = {\lambda} \smpc s \smpc  e^T \quad\text{fixed}
 \eea
 The resulting matrix is parabolic
 \bea
 B_TMB_T^{-1}\ \longrightarrow \ M=\biggl(\, \begin{array}{cc} 1& \spc -  \frac{\lambda\spc p_+ }{\sin\gamma}\spc e^{-2\ii u_3}\\0&1\end{array}\biggr).
 \label{eq:boost-limit}
\eea

 The combination
 \eqref{eq:invariant-separation-one} coincides with the product of two twisted SYK correlators with complex conjugate holonomy jumps.
Complex
conjugation of the spinors acts in spacetime as the reflection $X\mapsto X^T$: it exchanges the ket and the bra Streicher jumps and sends $g$ to $g^{-1}$. The pairing of two SYK models therefore has a simple geometric meaning: it combines the two
chiral factors $z_1\wedge M z_2$ and $\overline{z_1\wedge M z_2}$ into a single real dS$_3$ invariant \eqref{eq:invariant-separation-one}.

\section{De Sitter scramblon and angular momentum}\label{app:dS-partial-waves}

\vspace{-1mm}

In this Appendix we give a more detailed geometric justification of the procedure followed in sections \ref{subsec:horizon-otoc} and \ref{sec:paired-otoc} to account for the angular momentum shift in the matter wavefunctions on the horizon screen relative to the observer locations.

\subsection*{Pole-to-horizon phase}

\vspace{-1mm}

As shown in section \ref{sec:paired-otoc}, the paired SYK correlators of the physical HKLL operators \eqref{eq:physical-operator-HKLL} reconstruct the amplitudes of bulk de Sitter  operators projected on the horizon $s-$wave. Worldline holography, on the other hand, aims to describe the amplitudes anchored on the geodesic worldline of the observer at the center of the static patch. In the probe limit, with gravity turned off, the dictionary between the two sets of observables follows directly from the free wave propagation between the horizon and the center of the patch. Using de Sitter symmetry it is sufficient to study this propagation for partial waves with given energy $\omega$ and angular momentum $\ell$. 

Via our holographic dictionary, a matter partial wave with given angular momentum $\ell$ is created by a rotating generalization of the scalar HKLL operator \eqref{eq:physical-operator-HKLL}
\bea
\mathbf V_{\!\ell}\smpc(t)=
\int\! \dd^2z\,
\left(\frac{\bar z}{z}\right)^{\ell/2}
K_{s}(t;z,\bar z)\,
V_L(z)V_L(\bar z).
\eea
Here we let the integral run over the full complex plane: following the fake circle philosophy of the SYK model, we initially extend the physical domain of ${\arg}(z)$ to run over the full range from $0$ to $2\pi$ and later restrict it to the physical KMS range. On the de Sitter side, this means that $\ell$ should be thought of as a quantized angular momentum on pure de Sitter. The restriction to the Schwarzschild-de Sitter angular circle $\phi = [-\alpha,\alpha]$ will be enforced at the end, when we will do the integral over the impact angle. 

Let ${{\mathbf V}_{\! \ell}(\omega)}$ denote the Fourier mode of $\mathbf{V}_\ell(t)$. We want to determine the phase factor that this mode accumulates in propagating from the pode to the horizon, relative to the $s$-wave 
\bea
{{\mathbf V}_{\! \ell}\smpc(\omega)} \quad \xrightarrow[\!\!\!\!\text{propagation}\scriptsize\strut\!\!\!\!\!\!\!] \qquad\quad \;
 e^{\ii(\Phi_{\ell}(\omega)-\, \Phi_0(\omega))} \, {\mathbf V}_{\! \ell}\smpc(\omega)
 \label{eq:phin-phase}
\eea
Since we have set $G_N\to 0$, this propagation phase does not yet include the effect of the scramblon interaction.

The phase \eqref{eq:phin-phase} can be deduced directly from the explicit form of the HKLL kernel. To this end, we first extend the kernel \eqref{eq:HKLL-kernel} into the bulk via
\bea
 K_{s}(t,\boldsymbol{x};\boldsymbol{z})
\, \is \, \biggl(\frac{e^{t}}{e^{2t}-(\boldsymbol{x}-\boldsymbol{z})^2}\biggr)^{1-2\ii s}\,.
\eea
To follow the wave out to the future horizon, we write
${x}=\ii(e^t -e^u) e^{\ii\varphi}$ and 
use time translation and rotation invariance to temporarily set $z=1$. We then find that at late times\footnote{Restoring the dependence on the boundary coordinate $z=\rho e^{i\phi}$ amounts to shifting $u\to u-\log\rho$ and $\varphi\to\varphi-\phi$. The horizon partial wave therefore acquires the factor
\bea
\rho^{2is-1+i\omega}e^{-i\ell\phi}
=|z|^{2is-1+i\omega}
\left(\frac{\bar z}{z}\right)^{\ell/2}.
\eea
This recovers the $z$-dependence as that of the Fourier transformed HKLL operator $\mathbf V_\ell(\omega)$ at the pode.} 
\bea
 K_{s}(u,\varphi)
 \; & \to & \; \biggl(\frac{1}{2 e^u -2\ii\cos\varphi}\biggr)^{1-2\ii s}\,.
\eea
The HKLL partial wave with fixed energy and angular momentum at the horizon thus becomes
\bea
\psi_\ell(\omega)
 & \equiv & \int\! \dd  u 
   \int\! \frac{d\varphi}{2\pi}\,
   e^{\ii u \omega-\ii\ell\varphi}K_{s}(u,\varphi) \,
=\frac{2^{-1-\ii\omega}\Gamma(\ii\omega)}
{\Gamma(1-2\ii s)}\; \ii^\ell e^{\ii\Phi_\ell(\omega)},\\[2.5mm]
& & \qquad  \ \ e^{\ii \Phi_\ell} \, =\, \frac{\Gamma\bigl(\frac{1}{2}+ \frac{\ell}{2}-\frac{\ii\omega}{2}-\ii s\bigr)}
      {\Gamma\bigl(\frac{1}{2}+ \frac{\ell}{2}+\frac{\ii\omega}{2}+\ii s\bigr)}\,.
\eea
Here we recognize $e^{\ii \Phi_\ell}$ as the same phase factor found in equation \eqref{eq:phinm}.
After factoring out the common $s$-wave propagation amplitude, we thus find that the horizon and observer modes are related via
\bea
\widetilde{\mathbf V}_\ell(\omega)
=\frac{\psi_\ell(\omega)}{\psi_0(\omega)}
\,\mathbf V_\ell(\omega)
=\ii^\ell e^{\ii\Phi_\ell(\omega)-\ii\Phi_0(\omega)}
\,\mathbf V_\ell(\omega).
\eea
Evaluating this ratio at $(n,\omega_1)$ and $(m,\omega_3)$
reproduces the two wave function phases.\footnote{The extra factor $\ii^{\ell}$ can be absorbed into a  common shift of the angular origins by $\pi/4$.}
\def\y{{\textcolor{gray}{y}}}
\def\yh{{\textcolor{gray!80!black}{y^{\frac 1 2}}}}

\medskip

\subsection*{Scramblon exchange} 
\vspace{-1mm}

The shockwave has a non-trivial angular profile as a function of the impact angle $\phi$.  The scramblon thus transfers angular momentum to the matter waves. The result, as depicted in figure \ref{fig:angular-momentum-transfer}, is that the matter angular momentum at the horizon in general differs from that at the poles. The shockwave interaction via a scramblon mode with angular momentum  $n$ shifts the particle angular momentum $\ell$ by the corresponding amount. Schematically
\bea
 {\mathbf V}_{\! \ell}(\omega) \quad \, \xrightarrow[\!\!\!\text{scramblon}\scriptsize\strut\!\!\!\!\!] \qquad\quad \; \;
\, {\mathbf V}_{\nspc \ell+ n}(\omega)\,.
\eea
Here the arrow indicates only half of the total scramblon exchange, namely, the one that affects the propagation from the pode to the holographic screen at the horizon. In practice, via our partial wave decomposition of the four matter waves, we split the coordinate shift due to the shockwave into two halves, first from north-pole-to-screen then from screen-to-south-pole. As shown below, each half scramblon induces its own angular momentum shift. 
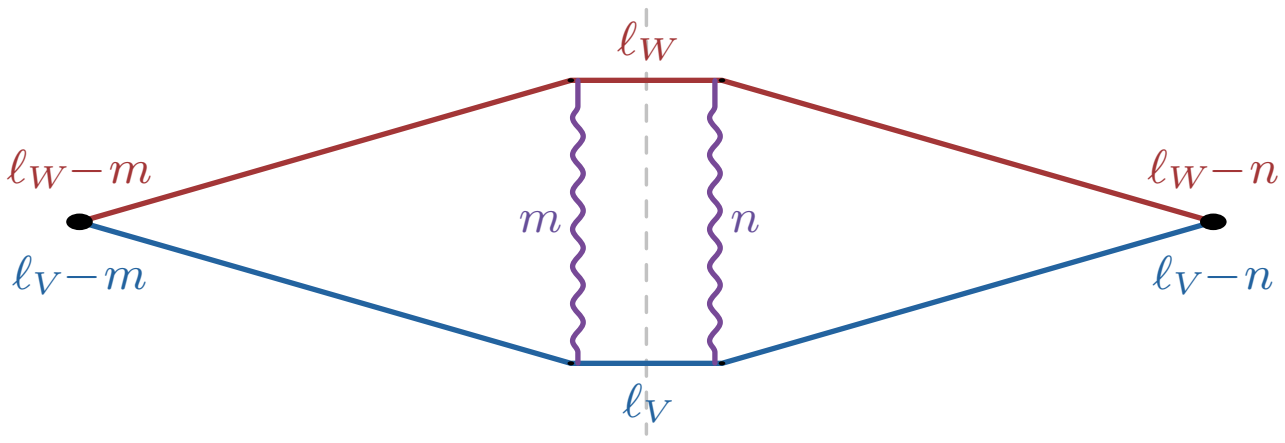
\[
\begin{tikzpicture}[rotate=90, font=\footnotesize, xscale=.78,yscale=-1.25,
  line cap=round, line join=round,
  equator/.style={gray!48,dash pattern=on 3pt off 3pt,line width=.65pt},
  trajectoryv/.style={blue,line width=1pt},  
  trajectoryw/.style={red,line width=1pt},
  angle/.style={purple!90!blue,line width=1pt},
  scramblon/.style={purple,line width=1pt,decorate,
    decoration={snake,amplitude=1pt,segment length=7pt,
      pre length=2pt,post length=2pt}}
]
\def\R{3.15} 
\def\b{.4}
\def\tilt{0}
\def\poleheight{2.20}
\def\tv{245}
\def\tw{295}
\pgfmathsetmacro{\ct}{cos(\tilt)}
\pgfmathsetmacro{\st}{sin(\tilt)}
\coordinate (O) at (0,0);
\coordinate (N) at (0,3);
\coordinate (S) at (0,-3);
\coordinate (v) at
  (-1.2,0);
\coordinate (w) at
  (1.2,0);
  \coordinate (v0) at
  (-1.8,0);
\coordinate (w0) at
  (1.8,0);
\coordinate (v1) at
  (-1.2,.4);
\coordinate (w1) at
  (1.2,.4);
\coordinate (v2) at
  (-1.2,-.4);
\coordinate (w2) at
  (1.2,-.4);
\draw[equator] (w0)--(v0);
\draw[trajectoryw] (N)--(w1)--(w2)--(S);
\draw[trajectoryv] (N)--(v1)--(v2)--(S);
\draw[scramblon,rotate=\tilt]
  ({.9*\R*cos(\tv)},{\b*sin(\tv)})
  arc[start angle=\tv,end angle=\tw,x radius=.9*\R,y radius=0];
\draw[scramblon,rotate=\tilt]
  ({.9*\R*cos(\tv)},{-\b*sin(\tv)})
  arc[start angle=\tv,end angle=\tw,x radius=.9*\R,y radius=0];
\node[above=0pt,red] at (w) {${\ell}_\vW$};
\node[below=0pt,blue] at (v) {${\ell}_\vV$};
\node[above=2.5pt,red] at (N) {${\ell}_\vW\!-\! {n}$};
\node[below=2.5pt,blue] at (N) {${\ell}_\vV\!-\! {n}$};
\node[above=2.5pt,red] at (S) {${\ell}_\vW\!-\! {m}$};
\node[below=2.5pt,blue] at (S) {${\ell}_\vV\!-\! {m}$};
\node[right=12pt] at (0,0) {\textcolor{purple!80!blue}{$n$}};
\node[left=12pt] at (0,0) {\textcolor{purple!80!blue}{$m$}};
\foreach \p in {N,S} \fill (\p) circle[radius=2pt];
\foreach \p in {v1,w1,v2,w2} \fill (\p) circle[radius=.5pt];
\end{tikzpicture}
\]
To project onto an observer $s$-wave amplitude, we should set $\ell_\vV=\ell_\vW=n=m$. The horizon $s$-wave amplitude, on the other hand, corresponds to setting $\ell_\vV= \ell_\vW = 0$. 

To better understand how the angular momentum shift enters the scattering amplitude, it is useful to introduce the matter operator ${\mathbf{V}}(\omega,\varphi)$ via
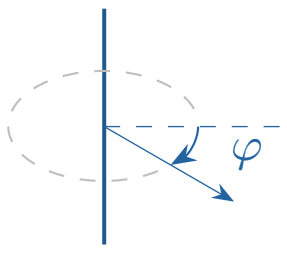
\bea
\qquad {{\mathbf V}(\omega,\varphi)}
\is \sum_{{\ell}\spc \in \mathbb{Z}}\,  e^{{\ii  \ell \varphi}}\; {{\mathbf V}_{\!\ell}(\omega)} \qquad \quad \raisebox{-8mm}{
\begin{tikzpicture}[xscale=.9,yscale=-.52,opacity=1,>=Stealth,font=\footnotesize]
 \begin{scope}[xshift=-2.35cm]
  \draw[\darkpurple,line width=.75pt]  (0,-1.5) -- (0,1.5);
  \coordinate (W3) at (220:1.0);
  \coordinate (V2) at (45:1.1);
  \coordinate (W1) at (0:1);
  \coordinate (V4) at (180:1);
  \draw[blue,line width=.25pt,->,yshift=0] (0,0)--(45:1.35);   
  \draw[blue,line width=.25pt,dashed,yshift=0] (0,0)--(0:1.4);
  \draw[blue,->,yshift=0] (0:0.69) arc[start angle=0,end angle=45,radius=0.69];
  \draw[lightgray,dashed,yshift=0] (55:0.69) arc[start angle=55,end angle=350,radius=0.7];
  \node[blue,right,yshift=-7] at (V2) { };  
  \node[blue,fill=none,inner sep=1pt,yshift=-12] at (335:1.09) {\footnotesize $\ \varphi$};
 \end{scope}
 \end{tikzpicture}}
 \label{eq:v-with-deflect}
\eea
If we would take the observer-centric perspective, we can interpret this operator as the emission/absorption of a $V$ particle in a given angular direction $\varphi$,  defined relative to some local frame. From the holographic screen perspective, on the other hand, the angle $\varphi$ represents the location where the $V$ particle crosses the horizon, relative to some reference point.
The choice of worldline framing or reference point drops out of the final amplitude: at the end, we project back to the rotation invariant propagators by integrating over all values of the angle $\varphi$.

In the following, let ${{\mathbf V}(\omega,\varphi)}$ denote the mode at the holographic screen and 
$\widetilde{{\mathbf V}}(\omega,\varphi)$ denote the same mode as seen by the observer. The two modes are related by the screen to pode propagation and the scramblon angular momentum shift. Going from screen to pole, they act in order
\bea
{{\mathbf V}(\omega,\varphi)} \quad \, \xrightarrow[\!\!\!\text{scramblon}\scriptsize\strut\!\!\!\!\!] \qquad\quad \; \;
e^{-\ii n \varphi} \, {\mathbf V}(\omega,\varphi) \quad \xrightarrow[\!\!\!\!\text{propagation}\scriptsize\strut\!\!\!\!\!\!\!] \qquad\quad \;
 \widetilde{\mathbf V}(\omega,\varphi) 
\label{eq:two-step-propagation}
\eea
We find that the mode at the observer location takes the form
\bea
\label{eq:tildeveevarphi}
\widetilde{\mathbf V}(\omega,\varphi)\, =\, \sum_{\ell\in \mathbb{Z}} \; e^{\ii(\Phi_{\ell}-\, \Phi_0)} \,e^{\ii(\ell -  n) \varphi} \,  {{\mathbf V}_{\! \ell}(\omega)}\, 
\eea

\subsection*{Two s-wave amplitudes}

We can now project onto an $s$-wave by integrating over $\varphi$. Applying the projection directly at the screen gives 
\bea
\int\!\dd\varphi \; {\mathbf V}(\omega,\varphi)\, = \, \mathbf{V}_{\! 0}(\omega) \qquad \qquad\quad \ \mbox{(horizon $s$-wave)}
\eea
However, applying the $s$-wave projection at the observer location gives 
\bea
\int\!\dd\varphi \, \widetilde{\mathbf V}(\omega,\varphi)\spc = \spc e^{\ii(\Phi_{n}-\, \Phi_0)}\spc  \mathbf{V}_{\! n}(\omega) 
\qquad \quad \mbox{(observer $s$-wave)}
\eea
As expected, we see that the two $s$-wave projections give a different result.

We can formulate the above as a quantum gravity statement as follows. Suppose we promote the impact angle $\phi$ and matter angular momenta $\ell_\vV$ and $\ell_\vW$ to operators. The impact angle operator $\hat{\phi}$ by definition does not commute with the angular momentum operators of the matter particles: acting with a scramblon mode $e^{in \hat{\phi}}$ shifts the eigenvalues of $\hat{\ell}_\vV$ and $\hat{\ell}_\vW$ by $n$ units. 
This shift illustrates that $\hat{\phi}$, $\hat{\ell}_\vV$ and $\hat{\ell}_\vW$ have non-zero commutators
\bea
[\spc \hhat{\phi}, \hhat{\ell}_\vV\spc ] = 
[\spc \hhat{\phi}, \hhat{\ell}_\vW\spc ] = \ii
\eea
This  leads to the following simple prescription for relating the  OTOC amplitude on the holographic screen to the OTOC amplitude on the observer worldline. The scattering matrix for particles with given two-particle angular momentum $\ell_\vV$ and $\ell_\vW$ and impact angle $\phi$ is now operator valued. Schematically, we can then define two different OTOCs
\bea
\widehat{\mathcal F}_{\rm hor}  \is   
{\cal S}(Q,\hhat{\pphi})\, \Psi_\vV(\hat\ell_\vV) \, \Psi_\vW(\hat{\ell}_\vW) 
\label{eq:scattering-operator-apps}\\[2mm]
\widehat{\mathcal F}_{\rm obs} \is  
\, \Psi_\vV(\hat\ell_\vV) \, \Psi_\vW(\hat{\ell}_\vW) \; {\cal S}(Q,\hhat{\pphi})
\label{eq:scattering-operator-appo}
\eea
with $\mathcal{S}(Q,\phi)$ given in \eqref{eq:sn-partial-wave} and $\Psi_j({\ell}\spc)$ the external wave functions for a mode with angular momentum $\ell$. Passing the matter wave functions through the scattering kernel amounts to switching from the horizon to the observer perspective. Setting $\ell_\vV = \ell_\vW = 0$ in the first equation gives the $s$-wave amplitudes on the horizon. Setting $\ell_\vV = \ell_\vW = 0$ in the second equation gives the $s$-wave amplitude for the observer.

\bibliographystyle{JHEP}
\bibliography{ref}

\end{document}